\documentclass[a4paper,review]{cas-sc}

\usepackage[section]{placeins} 
\usepackage{amssymb}
\usepackage{amsthm}
\usepackage{amsmath}
\usepackage{upgreek}
\usepackage{pdflscape}
\usepackage{listings}
\usepackage{multirow}
\usepackage[percent]{overpic}
\usepackage{multicol}
\usepackage{color}
\usepackage{stmaryrd}
\usepackage{algorithm}
\usepackage{algorithmic}
\usepackage{xfrac}
\usepackage[capitalise]{cleveref}
\usepackage{booktabs}
\usepackage{soul}
\usepackage[section]{placeins}
\usepackage{calc}
\usepackage{xcolor}
\usepackage[titletoc]{appendix}
\usepackage{siunitx}
\usepackage[sort&compress,square,numbers]{natbib}

\usepackage{graphicx}
\usepackage{graphics}
\usepackage{wrapfig}
\usepackage{float}
\usepackage{subfig}
\usepackage[percent]{overpic}
\usepackage{varwidth}
\usepackage{tikz}
\usepackage{pgfplots}
\usepackage{adjustbox}
\usetikzlibrary{arrows,matrix,positioning,fit}
\usetikzlibrary{shapes,positioning}
\usetikzlibrary{backgrounds}
\usepackage{tikz-layers}
\usepgfplotslibrary{fillbetween}
\usetikzlibrary{intersections}
\pgfplotsset{compat=1.14}
\usepgfplotslibrary{colorbrewer}
\usepgfplotslibrary{patchplots}
\usepgfplotslibrary[colorbrewer]
\usetikzlibrary{pgfplots.colorbrewer}
\usetikzlibrary[pgfplots.colorbrewer]
\usepgfplotslibrary{units}
\usetikzlibrary{spy}
\usepackage{pgfplotstable}
\usepackage{arrayjobx}
\graphicspath{ {./figs/} }
\usetikzlibrary{external}
\pgfplotsset{compat=1.18}

\newlength\myheight
\newlength\mydepth
\settototalheight\myheight{Xygp}
\newcommand*\inlinegraphics[1]{%
  \settototalheight\myheight{Xygp}%
  \settodepth\mydepth{Xygp}%
  \raisebox{-\mydepth}{\includegraphics[height=\myheight]{#1}}%
}
\newcommand\orcid[1]{\href{https://orcid.org/#1}{\inlinegraphics{orcid_16x16.png}}}

\makeatletter
\def\BState{\State\hskip-\ALG@thistlm}
\makeatother

\newdefinition{definition}{Definition}[section]

\begin{document}

\title [mode = title]{Implicit Time Stepping for Higher Order Flux-Reconstruction Schemes}         
\shorttitle{}
\shortauthors{R. Modi \textit{et al.}}

\author[1]{Rishit B. Modi}[orcid=0009-0008-2353-9515]
\cormark[1]
\address[1]{Department of Ocean Engineering, Texas A\&M University, College Station, TX 77843}

\credit{Conceptualization, Implementation, Writing-original draft, Writing-review and editing}

\author[2]{Mark W. Lohry}

\address[2]{NASA Langley Research Center, Hampton, VA 23681}

\credit{Conceptualization, Writing-review and editing}

\author[3]{Luigi Martinelli}[]

\address[3]{Department of Mechanical and Aerospace Engineering, Princeton University, Princeton, NJ 08544}

\credit{Conceptualization, Writing-review and editing}
\author[1]{Freddie D. Witherden}[orcid=0000-0003-2343-412X]
\credit{Conceptualization, Implementation, Funding acquisition, Writing-review and editing}

\cortext[cor1]{Corresponding author}


\begin{abstract}
We present a GPU-efficient implicit time--stepping framework for high-order compressible flow simulations based on Jacobian-Free Newton–Krylov (JFNK) methods, focusing on reducing the dominant cost associated with block Jacobi preconditioner application. The proposed approach investigates two strategies: mixed-precision arithmetic for improving the throughput of element-local dense matrix vector products and K-Means clustering to reduce the number of unique element Jacobians by reusing  preconditioners across similar elements. These techniques reduce the computational and memory overhead associated with preconditioner application. The method is implemented in the PyFR framework and evaluated on representative compressible flow problems, including the Taylor–Green vortex, flow over a SD7003 airfoil and a NACA 0021 airfoil in deepstall at $60^{\circ}$ angle of attack.  Results demonstrate that preconditioner clustering can substantially reduce the wall-clock time, enabling the resulting implicit scheme to outperform explicit time stepping by a factor of 2.9$\times$.

\end{abstract}




\maketitle
\section{Introduction}
High-order numerical methods have become increasingly attractive for computational fluid dynamics (CFD) because they provide superior accuracy per degree of freedom and lower numerical dissipation than traditional low-order discretizations \cite{HesthavenNodalDiscontinuousGalerkin2008}. Among these approaches, the Flux Reconstruction (FR) method introduced by Huynh \cite{Huynh2007} provides a unified framework encompassing several established high-order methods, including discontinuous Galerkin (DG) and spectral difference (SD) schemes. The subsequent development of energy-stable correction functions \cite{Vincent_Castonguay_Jameson_2010} established a robust theoretical foundation for FR methods and contributed to their widespread adoption for the simulation of compressible flows on unstructured meshes. Owing to their element-local formulation and compact communication pattern, FR methods are particularly well suited to massively parallel computing platforms such as graphics processing units (GPUs), as demonstrated by frameworks such as PyFR \cite{Witherden_Farrington_Vincent_2014}.

High-order discretizations of the compressible Navier--Stokes equations are commonly advanced in time using explicit Runge--Kutta schemes. However, explicit timesteps are constrained by stability restrictions associated with the Courant--Friedrichs--Lewy (CFL) condition \cite{Courant_Friedrichs_Lewy_1986}. These restrictions become increasingly severe at higher polynomial orders and on the small elements required to resolve boundary layers. Moreover, explicit schemes must remain stable with respect to acoustic modes, whose propagation speeds can greatly exceed the convective velocity at low Mach numbers, further restricting the timestep. As a result, explicit time integration can become prohibitively expensive for simulations involving fine spatial discretizations or long physical integration times. These limitations are particularly severe for high-Reynolds-number turbulent flows, where resolving thin boundary layers and small turbulent scales necessitate highly refined meshes. In such cases, the smallest elements impose restrictive CFL constraints, forcing timesteps that are often several orders of magnitude smaller than those required for temporal accuracy. Consequently, the computational cost is dominated by the large number of timesteps needed to reach the desired physical time. Implicit time integration alleviates these stability restrictions by permitting substantially larger timesteps. This reduction in the number of timesteps makes implicit methods an attractive approach for high-order computational fluid dynamics simulations, particularly for large-scale, high-fidelity engineering applications.

The computational efficiency of implicit methods depends critically on the solution of the nonlinear systems arising at each timestep. Matrix-free Jacobian-Free Newton--Krylov (JFNK) methods have become a popular approach because they eliminate the need to assemble and store the global Jacobian matrix while retaining the fast local convergence of Newton's method \cite{Knoll_Keyes_2004a}. Jacobian-vector products are approximated using finite-difference directional derivatives, allowing Krylov subspace methods such as Generalised Minimal Residual (GMRES) to solve the linearized systems without explicit Jacobian formation. However, the convergence of GMRES depends on the spectral properties and non-normality of the linearized operator, which can be modified through preconditioning to improve convergence. Considerable research has been devoted to the development of efficient implicit solvers for high-order finite element and discontinuous discretizations. Bassi and co-workers developed an implicit discontinuous Galerkin solver accelerated by a spectral $\wp$-multigrid strategy employing a semi-implicit Runge--Kutta smoother \cite{Bassi_Franchina_Ghidoni_Rebay_2010}. They demonstrated that the proposed approach significantly improves computational efficiency compared with conventional implicit time integration and non-spectral $\wp$-multigrid methods. However, the assessment was limited to two-dimensional inviscid and viscous compressible flow problems. Per-Olof Persson and Jaime Peraire proposed a matrix-free Newton--GMRES \cite{Persson_Peraire_2008} solver for implicit discontinuous Galerkin methods using ILU(0) preconditioning. While effective on CPUs, ILU(0) is generally impractical on GPUs because of its limited parallelism and substantial memory requirements for storing the incomplete LU factors. Fidkowski et. al. \cite{Oliver_Fidkowski_Darmofal} proposed a spectral p-multigrid solver for high-order discontinuous Galerkin discretizations of the compressible Navier--Stokes equations, employing an element-line Jacobi smoother. The method was demonstrated on 2D compressible flow problems and relies on specialized line smoothers which are difficult to extend efficiently to complex 3D unstructured meshes and modern GPU architectures. Mavriplis and collaborators have made substantial contributions through the development of multigrid and matrix-free solution strategies for high-order discretizations, significantly improving the efficiency of implicit steady-state solvers \cite{Mavriplis_2002, Burgess_Mavriplis_2011}. While these studies have significantly advanced implicit high-order CFD, comparatively less attention has been devoted to reducing the computational cost of element-local preconditioners through reduced-precision arithmetic and clustering-based approximations within GPU-accelerated frameworks.

Among the various preconditioning strategies, element-local block-Jacobi preconditioning offers an attractive balance between convergence improvement and parallel scalability. By retaining only the diagonal Jacobian block associated with each element, the preconditioner can be constructed and applied locally, making it naturally suited to distributed-memory parallelism and GPU execution. However, applying these dense blocks can account for a significant fraction of the computational cost of implicit FR solvers. In three dimensions, the number of solution degrees of freedom per element scales as $\mathcal{O}(p^3)$, where $p$ is the polynomial order, so storing a dense element-local block requires $\mathcal{O}(p^6)$ memory. The cost of applying each block likewise scales as $\mathcal{O}(p^6)$, making preconditioner application an increasingly significant performance bottleneck at high polynomial orders.
In this work, we investigate three strategies for accelerating block-Jacobi preconditioning in an implicit FR solver: mixed-precision arithmetic to improve the performance of local dense linear algebra operations on GPUs, K-Means clustering to identify groups of similar element Jacobians, and extended freezing of the element-local Jacobian blocks to reduce preconditioner reconstruction costs. Jacobian freezing is employed in conjunction with both mixed precision and clustering to avoid expensive recomputation at every timestep.

The proposed methodology is assessed using representative benchmark problems, including the Taylor--Green vortex and practical compressible aerodynamic test cases. The numerical experiments examine temporal accuracy, nonlinear and linear solver convergence, preconditioner effectiveness, and overall computational performance. Particular attention is given to the impact of mixed-precision arithmetic and Jacobian clustering on the efficiency and robustness of implicit time integration. The principal contributions of this work are threefold. First, we develop a GPU-efficient implicit Flux Reconstruction framework based on ESDIRK time integration and matrix-free Jacobian-Free Newton--Krylov methods. Second, we investigate the use of mixed-precision arithmetic and K-Means clustering to reduce the computational cost of block Jacobi preconditioning. Finally, we present a comprehensive performance and accuracy study demonstrating the effectiveness of these techniques for accelerating implicit high-order CFD simulations on modern GPU architectures.

\section{Numerical Methodology}
\subsection{Governing Equations}
The 3-dimensional Compressible Navier-Stokes equations in conservative form can be expressed as 

\begin{equation}
{
	\frac{\partial \mathbf{U}}{\partial  t}+\boldsymbol{\nabla} \cdot\mathbf{f}=0, 
 }
\label{eq:NS}
\end{equation}

where ${\bf U}({\bf x}, t)$= $(\rho,\rho u_x,\rho u_y,\rho u_z,E)$, is the solution, $\rho$ is the density, ${\bf u}= (u_x,u_y,u_z)$ are the fluid velocity components in $x,y,z$ directions, respectively and $E$ is the total energy per volume of the fluid. Here, $\mathbf{f} =  \mathbf{f}(\mathbf{u}, \boldsymbol{\nabla} \mathbf{u})=\mathbf{f}^i-\mathbf{f}^v$ is the flux with $\mathbf{f}^i$ the inviscid flux given by
\begin{equation}
\mathbf{f}^i_{lm} =
\begin{pmatrix}
\rho u_m \\
\rho u_l u_m + p \delta_{lm}\\
u_m (E + p)
\end{pmatrix}
\end{equation}
where $p$ is given by 
\begin{equation}
    p=(\gamma-1)(E-\frac{1}{2}\rho ||\mathbf{u}||^2),
\end{equation}
where $\gamma=c_{p}/c_{v}$, where $c_{p}$ and $c_{v}$ are specific heat capacities at constant pressure and volume, respectively. The viscous flux is 
\begin{equation}
 \mathbf{f}^v_{lm}=\begin{pmatrix}
 0\\  
 \tau_{lm}\\  
 u_{l} \tau_{lm} - q_m\\
 \end{pmatrix}.
  \end{equation}
The components of the
stress–energy tensor are given by
\begin{equation}
    \tau_{lm}=\mu(\partial_l u_m + \partial_m u_l)-\frac{2}{3}\mu \delta_{lm} \boldsymbol{\nabla} \cdot \mathbf{u},
\end{equation}

The heat flux $q_m$ is given by 
\begin{equation}
q_m = -k \frac{\partial T}{\partial x_m}
\end{equation}

Using the ideal gas law, the temperature is 
\begin{equation}
T=\frac{1}{c_v}\frac{1}{\gamma-1}\frac{p}{\rho}
\end{equation}

The numerical methodology developed in this work is implemented within PyFR \cite{pyfrv203}, an open-source high-order computational fluid dynamics framework for solving the compressible Navier–Stokes equations on mixed unstructured meshes. PyFR employs the FR approach for spatial discretization, providing high-order accuracy on a range of element types including hexahedra, tetrahedra and prisms. The framework is designed for modern heterogeneous computing architectures and supports execution on CPUs and GPUs through multiple backends, including OpenMP, CUDA, HIP, and OpenCL. Parallel execution is achieved through domain decomposition using the Message Passing Interface (MPI), enabling efficient large-scale simulations on distributed-memory systems.
In the present work, PyFR serves as the platform for the development and assessment of the proposed implicit time-integration methodology. The underlying spatial discretization remains unchanged, allowing the impact of the temporal discretization and associated solver strategies to be isolated and evaluated.
\subsection{Flux Reconstruction}
The Flux Reconstruction (FR) approach as implemented in PyFR, constitutes a specific category of discontinuous spectral element methods. To introduce the foundational framework, consider a first-order hyperbolic conservation law expressed as:
\begin{equation}
\label{conservationlaw}
\frac{\partial u_\alpha}{\partial t} + \nabla \cdot \mathbf{f}_\alpha = 0,
\end{equation}
where $\alpha$ denotes the index of the field variable, $u_\alpha = u_\alpha(\mathbf{x}, t)$ represents the conservative field variables, and $\mathbf{f}_\alpha = \mathbf{f}_\alpha(u_\alpha)$ signifies the fluxes corresponding to $u_\alpha$. Throughout this section, repeated spatial and nodal indices that
do not appear as free indices on the left-hand side are implicitly
summed over their respective ranges. The element index $n$ and
field-variable index $\alpha$ are not summed. 

To numerically solve Eq.~(1) within a spatial domain $\Omega$ using the FR framework, the global domain must be partitioned into a collection of $N$ non-overlapping elements $\Omega_n$ such that:
\begin{equation}
\Omega = \bigcup_{n=1}^{N} \Omega_n, \quad \text{and} \quad \bigcap_{n=1}^{N} \Omega_n = \emptyset.
\end{equation} Each physical element $\Omega_n$ can be mapped onto a standard reference element $\hat{\Omega}$ through a coordinate mapping function $\mathcal{M}_n$, defined as:
\begin{equation}
\mathbf{x} = \mathcal{M}_n(\tilde{\mathbf{x}}), \quad \tilde{\mathbf{x}} = \mathcal{M}_n^{-1}(\mathbf{x}).
\end{equation}
Based on these mapping functions, the geometric Jacobian matrices are defined as follows:
\begin{equation}
\mathbf{J}_n = J_{nij} = \frac{\partial \mathcal{M}_{ni}}{\partial \tilde{x}_j}, \quad J_n = \det \mathbf{J}_n,
\end{equation}
\begin{equation}
\mathbf{J}_n^{-1} = J_{nij}^{-1} = \frac{\partial \mathcal{M}_{ni}^{-1}}{\partial \tilde{x}_j}, \quad J_n^{-1} = \det \mathbf{J}_n^{-1} = \frac{1}{J_n}.
\end{equation}

For each individual element $\Omega_n$, these Jacobian transformation matrices are utilized to map Eq.~(1) into the reference element space:
\begin{equation}
\frac{\partial u_{n\alpha}}{\partial t} + J_n^{-1} \tilde{\nabla} \cdot \tilde{\mathbf{f}}_{n\alpha} = 0
\end{equation}
where the transformed flux vector is defined by:
\begin{equation}
\tilde{\mathbf{f}}_{n\alpha} = \tilde{\mathbf{f}}_{n\alpha}(\tilde{\mathbf{x}}, t) = J_n(\tilde{\mathbf{x}}) \mathbf{J}_n^{-1}(\mathcal{M}_n(\tilde{\mathbf{x}})) \mathbf{f}_{n\alpha}(\mathcal{M}_n(\tilde{\mathbf{x}}), t).
\end{equation}
For curved elements, PyFR evaluates the geometric metric terms
$J_n, \mathbf{J}_n^{-1}$ using a conservative curl formulation
\cite{Kopriva_2006,Abe_2015}. This construction satisfies the
discrete metric identities and ensures free-stream preservation,
such that a spatially uniform solution remains unchanged by the
spatial discretization. Direct evaluation and interpolation of
the metric terms can otherwise introduce aliasing errors that
violate these identities.
In these formulations, $u_{n\alpha}$ and $\mathbf{f}_{n\alpha}$ represent the local solution state and flux vector within the element $\Omega_n$, respectively, while $\tilde{\nabla} = \partial / \partial \tilde{x}_i$ represents the gradient operator acting in the reference coordinate frame.
We define a set of internal solution points $\tilde{\mathbf{x}}_\zeta^{(u)}$ located within the reference element space, where $\zeta$ denotes the solution point index bounded by $0 \le \zeta < N^{(u)}$, and $N^{(u)}$ is the total count of solution points inside the reference element. A nodal polynomial basis set $L_\zeta^{(u)}(\tilde{\mathbf{x}})$ is established within the reference space, where the basis functions adhere to the Kronecker delta property:
\begin{equation}
L_\zeta^{(u)}(\tilde{\mathbf{x}}_\sigma^{(u)}) = \delta_{\zeta\sigma}.
\end{equation}
Furthermore, a set of surface flux points $\tilde{\mathbf{x}}_\zeta^{(f)}$ is distributed along the boundaries of the reference element, where $\zeta$ is the flux point index bounded by $0 \le \zeta < N^{(f)}$, with $N^{(f)}$ signifying the total number of interface flux points. These boundary locations are geometrically constrained such that flux points from adjacent elements match exactly at the element interfaces.

The first step of FR consists of interpolating the local solution values $u_{\zeta n\alpha}^{(u)}$ to each interface flux point $u_{\sigma n\alpha}^{(f)}$ using the nodal polynomial basis:
\begin{equation}
u_{\sigma n\alpha}^{(f)} = u_{\zeta n\alpha}^{(u)} L_\zeta^{(u)}(\tilde{\mathbf{x}}_\sigma^{(f)}).
\end{equation}

For the purposes of conservation, a unique, continuous common normal interface flux $\tilde{f}_{\sigma n\alpha}^{C(f\perp)}$ is computed at every flux point location. This value is derived using a chosen Riemann solver $\mathfrak{F}_\alpha$, which evaluates the discontinuous states at the current interface $u_{\sigma n}^{(f)}$, the state across the interface in the adjoining neighbor element $u_{\sigma n}^{\prime(f)}$, and the localized interface surface normal unit vector $\hat{\mathbf{n}}_\sigma^{(f)}$:
\begin{equation}
\tilde{f}_{\sigma n\alpha}^{C(f\perp)} = \mathfrak{F}_\alpha(u_{\sigma n}^{(f)}, u_{\sigma n}^{\prime(f)}, \hat{\mathbf{n}}_\sigma^{(f)}).
\end{equation}

The transformed local discontinuous flux  at the internal solution points $\tilde{\mathbf{f}}_{\sigma n\alpha}^{(u)}$ is computed directly using the physical flux function applied to the solution values $u_{\sigma n\alpha}^{(u)}$. These values are then projected to evaluate the local normal discontinuous flux at the boundary flux points:
\begin{equation}
\tilde{f}_{\sigma n\alpha}^{(f\perp)} = \mathbf{n}_\sigma^{(f)} \cdot \tilde{\mathbf{f}}_{\zeta n\alpha}^{(u)} L_\zeta^{(u)}(\tilde{\mathbf{x}}_\sigma^{(f)}).
\end{equation}

Finally, the complete transformed divergence of the continuous flux, $(\tilde{\nabla} \cdot \tilde{\mathbf{f}})_{\zeta n\alpha}^{(u)}$, is assembled at the solution points. This is done by transferring the flux discrepancy $(\mathfrak{F}_\alpha - f_{\sigma n\alpha}^{(f\perp)})$ from the boundary flux points into the interior via the gradient of a correction function $\tilde{\mathbf{g}}_\sigma^{(f)}(\tilde{\mathbf{x}})$, and summing it with the local discontinuous flux gradients:
\begin{equation}
\label{eq:divflux}
(\tilde{\nabla} \cdot \tilde{\mathbf{f}})_{\zeta n\alpha}^{(u)} = \left[ \tilde{\nabla} \cdot \tilde{\mathbf{g}}_\sigma^{(f)}(\tilde{\mathbf{x}}) \left\{ \mathfrak{F}_\alpha - f_{\sigma n\alpha}^{(f\perp)} \right\} + \tilde{\mathbf{f}}_{\nu n\alpha}^{(u)} \cdot \tilde{\nabla}L_\nu^{(u)}(\tilde{\mathbf{x}}) \right]_{\tilde{\mathbf{x}} = \tilde{\mathbf{x}}_\zeta^{(u)}}.
\end{equation}
This finalized divergence value is then utilized to advance the field variables at the solution points $u_{\zeta n\alpha}^{(u)}$ using an appropriate time integration technique. Given the spatial discretization scheme, the focus of the paper will be to efficiently integrate \cref{conservationlaw} in time. We use the Local Discontinuous Galerkin (LDG) \cite{Cockburn_Shu_1998a} approach for the diffusion terms.

\subsection{Temporal Discretization}
To advance the semi-discrete system of ordinary differential equations resulting from spatial discretization \cref{conservationlaw}, we consider the general initial value problem:

\begin{equation}
    \frac{d\mathbf{u}}{dt} = \mathbf{g}(t, \mathbf{u}), \quad \mathbf{u}(t^0) = \mathbf{u}^0,
\end{equation}

where $\mathbf{u} \in \mathbb{R}^N$ represents the vector of conserved variables and $\mathbf{g}(t, \mathbf{u})$ denotes the non-linear spatial residual operator, given by the divergence of flux ~\cref{eq:divflux}. Capturing boundary layer dynamics in wall-bounded flows requires extreme spatial resolution near solid boundaries \cite{Modi_Alhawwary_Witherden_Jameson_2026,Park_Witherden_Vincent_2017, Vermeire_Witherden_Vincent_2017}. For explicit time integrators, the combination of miniscule cell sizes and high-aspect-ratio elements introduces severe numerical stiffness, imposing a prohibitively small time step $\Delta t$ under the CFL criterion \cite{Courant_Friedrichs_Lewy_1986}. For physically stiff problems like high-Reynolds number aerodynamics or aeroacoustics, such explicit constraints render simulations computationally intractable. To achieve robust stability without sacrificing near-wall resolution, implicit temporal discretizations are necessary to advance the system at practical time scales.

While Backward Difference Formulation (BDF) schemes have been successfully applied for implicit time-integration in CFD \cite{Loppi_Witherden_Jameson_Vincent_2019,Jourdan_Wang_2021,Martinelli_Lohry_2020}, they are not self-starting and have a large start-up error associated with them \cite{Nishikawa_2019}. An attractive alternative is provided by Diagonally Implicit Runge–Kutta (DIRK) 
\cite{KennedyCarpenter2016,Birken_2013} methods, whose lower triangular Butcher tableau results in a sequence of uncoupled stage systems that can be solved independently in a forward manner. This avoids the simultaneous solution of all stage variables required by fully implicit Runge–Kutta methods. A particularly efficient subclass is Singly Diagonally Implicit Runge–Kutta (SDIRK) methods , in which all diagonal coefficients are identical. This property allows the same Jacobian matrix and associated preconditioner to be reused across all stages, significantly reducing the cost of repeated matrix assembly and factorization. SDIRK methods can be interpreted as a sequence of implicit Euler-like stages, with each stage requiring the solution of a nonlinear system. Investigations into compressible Navier-Stokes applications \cite{Bijl_Carpenter_Vatsa_Kennedy_2002} confirm that these formulations outperform conventional BDF schemes, delivering enhanced computational efficiency.

An $s$-stage SDIRK method advances the solution from time level $t^n$ to $t^{n+1} = t^n + \Delta t$ via the following sequence of stage updates:
\begin{align}
    \mathbf{u}^{(i)} &= \mathbf{u}^n + \Delta t \sum_{j=1}^{i} a_{ij} \mathbf{f}\left(t^n + c_i \Delta t, \mathbf{u}^{(j)}\right), \quad i = 1, 2, \dots, s, \label{eq:dirk_stage} \\
    \mathbf{u}^{n+1} &= \mathbf{u}^n + \Delta t \sum_{i=1}^{s} b_i \mathbf{f}\left(t^n + c_i \Delta t, \mathbf{u}^{(i)}\right),
\end{align}
where $a_{ij}$, $b_i$, and $c_i$ represent the characteristic coefficients of the scheme, typically organized within a Butcher tableau. 

At each implicit stage $i$, a non-linear system of algebraic equations must be solved for the unknown stage solution $\mathbf{u}^{(i)}$. Considering stage $i$, we can isolate the historical stage derivatives into an explicit state contribution $\mathbf{\hat{u}}^{(i)}$, defined as:
\begin{equation}
\label{eq:nonlinres}
    \mathbf{\hat{u}}^{(i)} = \mathbf{u}^n + \Delta t \sum_{j=1}^{i-1} a_{ij} \mathbf{f}\left(t^n + c_j \Delta t, \mathbf{j}^{(j)}\right),
\end{equation}
The implicit system can be cast as a root-finding problem for the stage residual $\mathbf{R}(\mathbf{u}^{(i)})$:
\begin{equation}
    \mathbf{R}(\mathbf{u}^{(i)}) = \mathbf{u}^{(i)} - \Delta t \, a_{ii} \mathbf{f}\left(t^n + c_i \Delta t, \mathbf{u}^{(i)}\right) - \mathbf{\hat{u}}^{(i)} = \mathbf{0}. \label{eq:stage_residual}
\end{equation}
Equation \eqref{eq:stage_residual} is solved iteratively using the Newton method.
While SDIRK methods present clear architectural benefits over BDF, they still require the evaluation and iterative solution of $s$ implicit systems per time step. To maximize execution efficiency, we motivate the use of Explicit Singly Diagonally Implicit Runge-Kutta (ESDIRK) schemes. An ESDIRK scheme imposes a structural constraint on the first stage of the multi-stage sequence, specifying that $a_{11} = 0$ with $c_1 = 0$. Consequently, the first stage degenerates into a purely explicit evaluation utilizing the known state from the previous time step:
\begin{equation}
    \mathbf{u}^{(1)} = \mathbf{u}^n, \mathbf{f}^{(1)} = \mathbf{f}(t^n, \mathbf{u}^n).
\end{equation}
\section{Jacobian-Free Newton-Krylov Framework} \label{sec:jfnk_framework}

To solve the non-linear stage residual equation \cref{eq:nonlinres} at each implicit Runge-Kutta stage, we employ a Newton-Krylov framework. An outer Newton iteration is used to linearize the non-linear system, while an inner Krylov subspace method is deployed to solve the resulting linear equations. Beginning with the outer loop, we linearize the non-linear stage residual $\mathbf{R}(\mathbf{u}^{(i)}) = \mathbf{0}$ \cref{eq:stage_residual} about the current stage state using a multivariate Taylor series expansion. Neglecting higher-order terms yields the linear system:
\begin{equation}
    \mathbf{J}(\mathbf{u}^{(i)}_k) \Delta \mathbf{u}^{(i)}_k = -\mathbf{R}(\mathbf{u}^{(i)}_k),
\end{equation}
where $\mathbf{J} = \left[ \mathbf{I} - \Delta t \, a_{ii} \left(\frac{\partial \mathbf{f}}{\partial \mathbf{u}}\right) \right]$ represents the system Jacobian matrix and $k$ is the Newton iteration index. Once the linear update $\Delta \mathbf{u}^{(i)}_k$ is computed, the non-linear state is updated via:
\begin{equation}
    \mathbf{u}^{(i)}_{k+1} = \mathbf{u}^{(i)}_k + \alpha \Delta \mathbf{u}^{(i)}_k,
\end{equation}
where $\alpha \in (0, 1]$ is a step-length scaling parameter governed by a globalization strategy. While a backtracking line-search method ~\cite{Dennis_Schnabel_1996} is implemented to guarantee global convergence under severe non-linear transients, numerical testing revealed that setting $\alpha = 1$ is entirely sufficient for the vast majority of problems targeted in this work. The Newton method is terminated based on a specified drop in the $L_2$-norm of the residual.
\begin{equation}
\|\mathbf{R}(\mathbf{u}^{(i)}_k)\|_2 \le \max \left( \tau_{\text{abs}}, \, \tau_{\text{rel}} \|\mathbf{R}(\mathbf{u}^{(i)}_0)\|_2 \right)
\end{equation}, 
 where $\tau_{\text{abs}}$ and $\tau_{\text{rel}}$ are the absolute and relative tolerances.

 Krylov subspace methods are widely used iterative methods \cite{Knoll_Keyes_2004a}  for solving the linear system of equations since these methods only require the matrix-vector product to carry-out the iteration. In general, Navier-Stokes equations don't produce symmetric Jacobian matrices. The Bi-Conjugate Gradient Stabilised (BiCGSTAB) and Transpose-free Quasi Minimal Residual (TFQMR) methods are Lanczos based methods used to solve non-symmetric problems. In both these methods, two matrix-vector products are required per iteration and the basis vectors are not normalised. As a result, we turn our attention to using the Generalized Minimal Residual (GMRES) \cite{Saad_Schultz_1986a} method. For complex, multi-scale physical systems particularly wall-bounded flows containing high-aspect-ratio grid cells, the system matrix becomes exceptionally ill-conditioned, demanding a massive number of GMRES iterations \cite{Knoll_Keyes_2004a,nektar} to converge. Traditionally, the GMRES solver is equipped with a preconditioner \cite{Oliver_Fidkowski_Darmofal,Ahrabi_Mavriplis_2018,Mavriplis_2002,Persson_Peraire_2008} to accelerate convergence. A right-preconditioning strategy is used in this work: 
\begin{equation}
    \mathbf{J} \mathbf{M}^{-1} \left( \mathbf{M} \Delta \mathbf{u}^{(i)}_k \right) = -\mathbf{R}(\mathbf{u}^{(i)}_k),
\end{equation}
where $\mathbf{M}^{-1}$ represents the preconditioning operator. Right-preconditioning is specifically chosen because it preserves the exact residual of the original, non-preconditioned system, making the GMRES stopping criteria directly representative of the true algebraic residual.

Explicit storage of the analytical Jacobian matrix introduces a severe hardware bottleneck in large-scale simulations. Consider a representative fifth-order hexahedral mesh tracking the Navier-Stokes equations with 125 nodes and 5 degrees of freedom per node yields a local Jacobian matrix size of $625 \times 625$. Because each 3D hexahedron communicates with 6 neighboring elements, the storage allocation scales to approximately 22 megabytes per element. For a typical mesh consisting of $10^5$ elements~\cite{Vermeire_Witherden_Vincent_2017}, the total memory requirement increases to $\approx 2.2$~terabytes. Storing a matrix of this magnitude is unfeasible on modern distributed clusters or memory-constrained GPU accelerators. To circumvent this limitation, a Jacobian-Free Newton-Krylov (JFNK) solver is deployed, allowing the implicit system to be solved using spatial residual evaluations without ever allocating memory for the global matrix entries.
The GMRES solver does not require the individual algebraic entries of the matrix $\mathbf{J}$ at any point; it only requires the action of the matrix on a preconditioned basis vector. Taking advantage of this, the JFNK framework approximates the matrix-vector product using a first-order, one-sided directional numerical differentiation:
\begin{equation}
    \mathbf{J}(\mathbf{u}) \Delta\mathbf{ u}_j \approx \frac{\mathbf{R}(\mathbf{u} + \epsilon \Delta \mathbf{ u}_j) - \mathbf{R}(\mathbf{u})}{\epsilon},
\end{equation}
where $\mathbf{u}$ is the current Newton state, $\Delta \mathbf{ u}_j$ is the right-preconditioned Krylov vector, and $\epsilon$ is a small scalar perturbation parameter. Substituting the specific definition of our system Jacobian into this approximation yields:
\begin{equation}
    \mathbf{J}(\mathbf{u}) \Delta \mathbf{ u} = \left[ \mathbf{I} - \delta t \, a_{ii} \left(\frac{\partial \mathbf{f}}{\partial \mathbf{u}}\right) \right] \Delta \mathbf{ u} \approx \Delta\mathbf{ u} - \delta t \, a_{ii} \left[ \frac{\mathbf{f}(t, \mathbf{u} + \epsilon \Delta \mathbf{u}) - \mathbf{f}(t, \mathbf{u})}{\epsilon} \right].
\end{equation}

\begin{algorithm}[]
\caption{Jacobian-Free Newton-Krylov (JFNK) with Right-Preconditioned GMRES}\label{alg:jfnk_gmres_fixed}
\begin{algorithmic}[1]
\STATE Initialize Newton iteration counter: $k \gets 0$
\STATE Set initial guess for the stage solution: 
$\mathbf{u}_0 \gets \mathbf{u}^{(i)}_0$
\STATE Evaluate initial non-linear stage residual: $\mathbf{R}_0 \gets \mathbf{R}(\mathbf{u}^{0})$
\STATE Store initial residual norm: $\beta_0 \gets \|\mathbf{R}_0\|_2$

\WHILE{$\|\mathbf{R}_{k}\|_2 > \max\left(\tau_{\text{rel}} \beta_0, \tau_{\text{abs}}\right)$}
    \STATE Define the linear system right-hand side: $\mathbf{b} \gets -\mathbf{R}_{k}$
    
    \item[] \COMMENT{Begin Inner GMRES Loop}
    \STATE Initialize Krylov solution: $\Delta\mathbf{ u}_0 \gets \mathbf{0}$
    \STATE Evaluate initial linear residual: $\mathbf{r}_0 \gets \mathbf{b} $
    \STATE Compute initial linear residual norm: $\beta \gets \|\mathbf{r}_0\|_2$
    \STATE Compute first Krylov basis vector: $\mathbf{v}_1 \gets \mathbf{r}_0 / \beta$
    
    \STATE Initialize inner loop counter: $j \gets 0$
    \FOR{ $j < m$}
        \STATE $j \gets j + 1$
        \STATE Apply right-preconditioning operator: $\mathbf{ x}\gets \mathbf{M}^{-1}\mathbf{v}_j$
        
        \STATE Compute dynamic perturbation parameter: 
        $\epsilon \gets \frac{\sqrt{1 + \|\mathbf{u}_k\|\varepsilon_{\text{mach}}}}{\|\mathbf{x}\|}$
        
        \STATE JFNK: 
        $\mathbf{w}_j \gets ({\mathbf{R}(\mathbf{u}_k + \epsilon \mathbf{x}) - \mathbf{R}_k}) / \epsilon$


        \FOR{$i = 1,\ldots,j$}
            \STATE $h_{i,j} \gets \mathbf{v}_i^{T}\mathbf{w}_j$
            \STATE $\mathbf{w}_j \gets \mathbf{w}_j - h_{i,j}\mathbf{v}_i$
        \ENDFOR
        \STATE $h_{j+1,j} \gets \|\mathbf{w}_j\|_2$
        \IF{$h_{j+1,j} = 0$}
        \STATE \textbf{break} 
        \ENDIF
        \STATE $\mathbf{v}_{j+1} \gets \mathbf{w}_j / h_{j+1,j}$
        \STATE Update the upper Hessenberg matrix $\mathbf{H}$ with coefficients
              $\{h_{1,j}, h_{2,j}, \ldots, h_{j+1,j}\}$

    \ENDFOR
    \item[] \COMMENT{End Inner GMRES Loop}
    \STATE Define $\mathbf{V}_{m} = [\mathbf{v}_1, \mathbf{v}_2, \dots, \mathbf{v}_{m}]$

    \STATE Compute $\mathbf{y}_{m} = argmin \|\beta e_{1} - \mathbf{H}_m y\|_2$
    
    \STATE Compute linear search direction: $\Delta \mathbf{u}_k \gets \mathbf{M}^{-1} \left( \sum_{i=1}^j y_{j,i} \mathbf{v}_i \right)$
    
    \STATE Update non-linear state (assuming full Newton step $\alpha=1$): $\mathbf{u}_{(k+1)} \gets \mathbf{u}_k + \Delta \mathbf{u}_k$
    \STATE Evaluate new non-linear stage residual: $\mathbf{R}_k \gets \mathbf{R}(\mathbf{u}_{k+1})$
    \STATE $k \gets k + 1$
\ENDWHILE

\STATE $\mathbf{u} \gets \mathbf{u}_k$
\RETURN $\mathbf{u}$
\end{algorithmic}
\end{algorithm}
The accuracy of the JFNK approximation hinges critically on the choice of the perturbation parameter $\epsilon$. If $\epsilon$ is too large, the approximation suffers from severe truncation errors due to the neglect of higher-order Taylor series terms. Conversely, if $\epsilon$ is too small, it approaches the machine epsilon ($\varepsilon_{\text{mach}}$), causing a catastrophic loss of significance due to floating-point round-off errors during the residual subtraction step. To balance these competing error mechanisms, $\epsilon$ is chosen \cite{Pernice_Walker_1998} based on the magnitudes of the underlying solution vectors:
\begin{equation}
    \epsilon = \frac{\sqrt{1 + \|\mathbf{u}^{(i)}_k\|\varepsilon_{\text{mach}}}}{\|\mathbf{v}\|},
\end{equation}
where $\varepsilon_{\text{mach}} \approx 1.11 \times 10^{-16}$ for double-precision calculations and $\mathbf{v}_j$ is the $j^{th}$ Krylov vector. This scaling ensures that the state perturbation remains well-conditioned across varying physical flow regimes. ~\cref{alg:jfnk_gmres_fixed} shows the JFNK method applied in PyFR. For the inner linear solver, a zero initial guess is strictly enforced across all iterations, since the non-linear updates $\Delta \mathbf{u}$ are mathematically expected to diminish asymptotically as the Newton loop approaches convergence. For purposes of computational efficiency, we use the classical Gram-Schmidt algorithm instead of the traditionally used modified Gram-Schmidt. No degradation of accuracy has been found in the numerical tests done using classical Gram-Schmidt. Restarting strategies for the GMRES algorithm are found to be unnecessary and are subsequently omitted. Additionally, rather than employing a static threshold, the GMRES relative tolerance ($\eta$) is dynamically regulated using a throughput-based Gaussian Process controller, as detailed in \ref{sec:krylovcontrol}.

\section{Block-Jacobi Preconditioning Framework} \label{sec:block_jacobi}

While the JFNK framework eliminates the massive memory footprint of the full Jacobian, the numerical stiffness associated with scale-resolving simulations of wall-bounded flows warrants the use of an effective preconditioner. Historically, several preconditioning strategies have been explored to remedy system ill-conditioning in computational fluid dynamics, though many encounter strict limitations on modern parallel architectures. Although $\text{ILU}(0)$ has been used as an effective preconditioner for Navier-Stokes equations \cite{Persson_Peraire_2006,Persson_Peraire_2008}, it presents severe operational bottlenecks on modern high-performance architectures such as Graphics Processing Units (GPUs). The forward and backward triangular substitutions required during the application phase of $\text{ILU}(0)$ are inherently sequential processes, failing to exploit the massive thread parallelism of GPU accelerators and demanding substantial global memory storage. Another popular preconditioning approach, especially in the context of higher-order schemes is  polynomial multigrid \cite{Jourdan,Jourdan_Wang_2022,Loppi_Witherden_Jameson_Vincent_2019,Lohry_Martinelli_2023,Mishra_Trojak_Witherden_2024}. Although $\wp$-multigrid methods with dual-time stepping use little memory, they take too long to converge and can be quite underwhelming in terms of computational efficiency for realistic 3D scale-resolving simulations.

To overcome these issues, a block-Jacobi preconditioning approach is utilized. The block-Jacobi method provides an ideal compromise for modern GPU-accelerated computing because it is completely decoupled at the element level, making it easy to parallelise. Additionally, the storage requirements for block-Jacobi is $1/7^{th}$ that of $\text{ILU(0)}$ for hexahedral elements, since block-Jacobi eliminates the inter-element coupling and hexes have 6 neighbours in 3 dimensions. For our purpose, we use a frozen block-Jacobi approach, where the Jacobians are frozen and only computed once at the beginning of the simulation and their inverses are stored for preconditioning the GMRES method.

\subsection{Mathematical Formulation and Local Finite Differences}

Under a block-Jacobi approach, the global preconditioning matrix $\mathbf{M}$ is constructed as a block-diagonal representation of the system Jacobian $\mathbf{J}$, where off-block couplings between distinct elements are omitted:
\begin{equation}
    \mathbf{M} = \text{diag}\left(\mathbf{J}_1, \mathbf{J}_2, \dots, \mathbf{J}_{n_{\text{eles}}}\right),
\end{equation}
where $n_{\text{eles}}$ denotes the total number of elements in the mesh, and $\mathbf{A}_e$ represents the local Jacobian block corresponding entirely to element $e$. In order to compute the block Jacobians, we use localized finite differences. Let $\mathbf{u}_e$ represent the local state vector belonging to element $e$. An individual entry of the flux Jacobian can be evaluated numerically as
\begin{equation}
    J_{ij} \approx \frac{R_{i}(\mathbf{u} + \epsilon_{j}\mathbf{e}_{j}) - R_{i}(\mathbf{u})}{\epsilon_{j}},
\end{equation}

\begin{figure*}
    \centering
    {\includegraphics[width=0.5\textwidth]{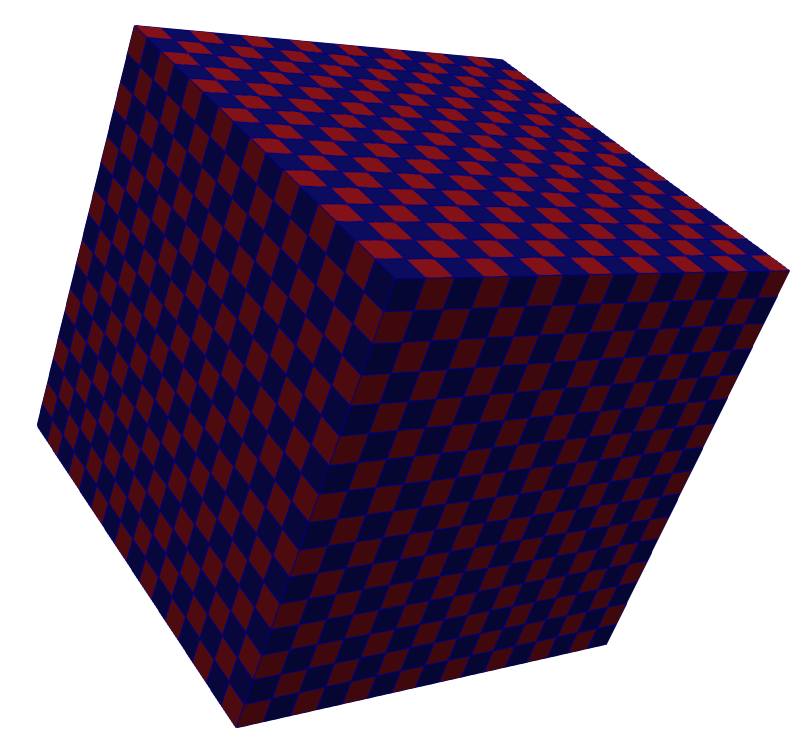}}%
    \caption{Mesh Colouring for a cuboidal hexahedral mesh in 3D}
    \label{fig:tgvcol}
\end{figure*}

where $\mathbf{e}_j$ is the $j^{th}$ basis vector. Only the diagonal blocks needed for the Jacobi preconditioner are stored. In the FR framework, the common interface flux is computed using a Riemann solver, thereby introducing coupling between adjacent elements. Consequently, this inter-element coupling prevents finite-difference perturbations from being applied simultaneously across all mesh elements. To avoid this, a mesh-colouring algorithm is deployed to ensure that any neighbouring elements are assigned different colours. The individual columns of the element-local Jacobians are then extracted by simultaneously perturbing elements that share the same colour. For a given configuration, this procedure requires a total of $n_{\text{col}} \times n_{\text{upts}} \times n_{\text{vars}}$ global residual evaluations, where $n_{\text{col}}$ represents the number of independent colour groups, $n_{\text{upts}}$ is the number of solution points per element, and $n_{\text{vars}}$ is the number of conserved variables (equal to 5 for the Navier-Stokes equations). \Cref{fig:tgvcol} shows a representative mesh colouring for a three-dimensional hexahedral box domain where neighbouring elements are assigned different colours.

\subsection{Memory Bandwidth Constraints and Motivation for Clustering}

During the inner GMRES loop, the right-preconditioning operator is applied at every single Krylov iteration via the operation $\Delta \mathbf{u}_j = \mathbf{M}^{-1}\mathbf{v}_j$. This results in a series of decoupled, element-local matrix-vector multiplications:
\begin{equation}
    \Delta \mathbf{ u}_e = \mathbf{M}_e^{-1} \mathbf{v}_e.
\end{equation}
From an execution standpoint, this operation has exceptionally low arithmetic intensity. Each floating-point entry of the local inverse matrix must be streamed out of global memory, utilized for a minimal number of multiply-accumulate operations and immediately discarded. Consequently, the preconditioner application phase is strictly memory bandwidth-bound. This is especially true at higher polynomial orders, since the size of the element local block-Jacobian scales as $\sim(\wp + 1)^6$. The continuous, high-volume streaming of these heavy element-local matrices across the device bus introduces severe bandwidth limitations on GPU architectures.

\section{Accelerating Preconditioner Application} \label{sec:accelerating_precon}

As established in the previous section, the element-local matrix-vector multiplications ($\Delta \mathbf{ u}_e = \mathbf{M}_e^{-1} \mathbf{v}_e$) executed during the right-preconditioning phase possess an exceptionally low arithmetic intensity and is heavily memory-bandwidth bound. To mitigate this data-transfer bottleneck and accelerate the preconditioner application loop, two primary algorithmic strategies can be pursued: reduced-precision storage and element-level clustering.

The first strategy targets a direct reduction in the volume of data transferred over the memory bus by utilizing reduced-precision storage for the local block-Jacobian matrices. While the primary solution state $\mathbf{u}$ and the spatial residual operator $\mathbf{R}$  maintain full precision (FP64/FP32) fidelity, the preconditioning matrix $\mathbf{M}$ acts only to accelerate the inner-GMRES iterations. As long as the tolerances for Newton method are satisfied, there should be no impact of accuracy of the solution. Consequently, the preconditioner matrices $\mathbf{M}_e^{-1}$ can be cast and stored in half-precision (FP16) formats. This transition  to FP16 storage yields a theoretical $4\times$ reduction in data throughput requirements for double precision and $2\times$ reduction for single precision simulations, directly resulting in a major execution speedup of the inner GMRES loops.

The second strategy we employ is Jacobian clustering. Instead of allocating and streaming a completely unique, heavy block matrix for every individual element in the mesh, elements exhibiting highly similar Jacobians can be grouped together. By identifying these elements, a single representative Jacobian operator can be calculated for an entire group, loaded once into high-bandwidth shared memory and reused for all elements within that group. This shifts the preconditioner application from being memory-bound to compute bound. 

\subsection{$K$-Means Clustering Framework} \label{subsec:kmeans}

To identify the grouping of Jacobians, an unsupervised machine learning approach via the $K$-means clustering algorithm is implemented. The objective of $K$-means clustering is to partition inverse block-Jacobians associated with $n_{\text{eles}}$ elements into $K$ distinct clusters ($\mathcal{C} = \{C_1, C_2, \dots, C_K\}$), where $K \ll n_{\text{eles}}$ is a user-defined parameter representing the number of representative inverse Jacobians stored in memory. In this framework, each element $e$ is represented by a multi-dimensional feature vector $\mathbf{x}_e \in \mathbb{R}^d$ constructed by flattening its local inverse block-Jacobian matrix $\mathbf{M}_e^{-1}$ into a vector, where the dimensionality $d$ corresponds to the total number of entries in the local block and is equal to  $(\text{n}_{upts} \times \text{n}_{vars})^2$. Formally, the algorithm iteratively solves a discrete optimization problem to minimize the within-cluster sum of squares (WCSS), defined mathematically as:
\begin{equation}
\label{eq:wcss}
    \arg\min_{\mathcal{C}} \sum_{k=1}^{K} \sum_{\mathbf{x}_e \in C_k} \|\mathbf{x}_e - \boldsymbol{\mu}_k\|^2,
\end{equation}
where $\boldsymbol{\mu}_k$ represents the centroid vector,  the mean block-Jacobian inverse of all elements assigned to cluster $C_k$. Since the application of the right-preconditioner requires the direct action of the inverse block-Jacobi operator, we perform the $K$-means clustering in the space of the inverted local matrices, $\mathbf{M}_e^{-1}$. Elements that experience highly similar physical regimes will possess nearly identical inverse operators, allowing them to be clustered together to share a single, representative inverse block-Jacobian. Mathematically, this can be viewed as a perturbation of the exact baseline block-Jacobi preconditioner.  

\subsubsection{Convergence Analysis of Clustering}
To assess how clustering modifies the block-Jacobi preconditioner,
we express the clustered inverse operator as a perturbation of
the unclustered operator. This formulation establishes a bound
on the difference between their stationary iteration matrices
and shows that the baseline block-Jacobi scheme is recovered
as the clustering error vanishes.

Let $\mathbf{J} \in \mathbb{R}^{N \times N}$ denote the fully
coupled Jacobian of the nonlinear system solved at an implicit
stage, and let
$\mathbf{D}=\operatorname{diag}(\mathbf{D}_1,\ldots,
\mathbf{D}_{n_{\mathrm{eles}}})$ contain its nonsingular
element-local diagonal blocks. The stationary iteration
associated with the baseline block-Jacobi preconditioner
has the error-propagation matrix \cite{Saad_2003a}
\begin{equation}
    \mathbf{G}
    = \mathbf{I}-\mathbf{D}^{-1}\mathbf{J}.
\end{equation}

Clustering replaces each element-local inverse block with
its assigned cluster centroid. The resulting approximate
inverse operator can be written as
\begin{equation}
    \widetilde{\mathbf{D}}^{-1}
    = \mathbf{D}^{-1}+\mathbf{E},
\end{equation}
where $\mathbf{E}$ is the block-diagonal perturbation
introduced by clustering. The corresponding stationary
iteration matrix is
\begin{align}
    \widetilde{\mathbf{G}}
    &= \mathbf{I}
       -\widetilde{\mathbf{D}}^{-1}\mathbf{J} \\
    &= \mathbf{G}-\mathbf{E}\mathbf{J}.
\end{align}
Consequently, the difference between the clustered and
baseline iteration matrices satisfies
\begin{equation}
    \|\widetilde{\mathbf{G}}-\mathbf{G}\|_2
    \le \|\mathbf{E}\|_2\|\mathbf{J}\|_2.
    \label{eq:cluster-iteration-perturbation}
\end{equation}

To relate this difference to the clustering error, let
$\mathbf{x}_e=\operatorname{vec}(\mathbf{D}_e^{-1})$
denote the flattened inverse block for element $e$,
and let $\boldsymbol{\mu}_{c(e)}$ denote its assigned
cluster centroid. The perturbation
block $\mathbf{E}_e$ satisfies
\begin{equation}
    \|\mathbf{E}_e\|_F
    = \|\mathbf{x}_e-\boldsymbol{\mu}_{c(e)}\|_2.
\end{equation}
Define the maximum cluster radius as
\begin{equation}
    \delta
    = \max_{1\le k\le K}
      \max_{\mathbf{x}_e\in C_k}
      \|\mathbf{x}_e-\boldsymbol{\mu}_k\|_2.
\end{equation}
Because $\mathbf{E}$ is block diagonal, its spectral
norm satisfies
\begin{equation}
    \|\mathbf{E}\|_2
    = \max_e\|\mathbf{E}_e\|_2
    \le \max_e\|\mathbf{E}_e\|_F
    = \delta.
\end{equation}
It follows that
\begin{equation}
    {
    \|\widetilde{\mathbf{G}}-\mathbf{G}\|_2
    \le \delta\|\mathbf{J}\|_2.
    }
    \label{eq:cluster-radius-bound}
\end{equation}
For a fixed $\mathbf{J}$, this bound shows that the
clustered iteration matrix approaches the baseline
block-Jacobi iteration matrix as $\delta\to 0$.

The clustering objective in \cref{eq:wcss} also provides
a direct measure of the perturbation:
\begin{equation}
    \mathrm{WCSS}
    = \sum_{e=1}^{n_{\mathrm{eles}}}
      \|\mathbf{x}_e-\boldsymbol{\mu}_{c(e)}\|_2^2
    = \|\mathbf{E}\|_F^2.
\end{equation}
Therefore,
\begin{equation}
    \|\mathbf{E}\|_2
    \le \delta
    \le \sqrt{\mathrm{WCSS}},
\end{equation}
and
\begin{equation}
    \|\widetilde{\mathbf{G}}-\mathbf{G}\|_2
    \le \sqrt{\mathrm{WCSS}}\,\|\mathbf{J}\|_2.
\end{equation}
Minimizing WCSS thus minimizes the squared Frobenius
distance between the clustered and baseline inverse
operators and reduces an upper bound on the difference
between their iteration matrices.

Finding a globally optimal $K$-means partition is
NP-hard in general
\cite{Aloise_Deshpande_Hansen_Popat_2009}.
The globally optimal WCSS is non-increasing with the
number of clusters, $K$. At $K=n_{\mathrm{eles}}$,
assigning each element to its own cluster gives
$\mathrm{WCSS}=0$ and $\mathbf{E}=\mathbf{0}$,
thereby recovering the baseline block-Jacobi
preconditioner exactly. However, because WCSS measures
the total squared clustering error, its reduction
does not necessarily imply a reduction in the
maximum cluster radius.

In practice, clustering is performed using Lloyd's algorithm
\cite{Lloyd_1982} with $K$-means++ initialization
\cite{kmeansplusplus}. The first center is selected uniformly
at random from the data points. Each subsequent center is
sampled according to
\begin{equation}
    P(\mathbf{x}_e)
    = \frac{D(\mathbf{x}_e)^2}
           {\sum_{j=1}^{n_{\mathrm{eles}}} D(\mathbf{x}_j)^2},
    \qquad
    D(\mathbf{x}_e)
    = \min_{\boldsymbol{\mu}\in S}
      \|\mathbf{x}_e-\boldsymbol{\mu}\|_2,
\end{equation}
where $S$ denotes the set of centers already selected.
This procedure favors inverse blocks that are farther
from the existing centers, promoting a more representative
initial distribution of cluster centers. However, because
Lloyd's algorithm generally converges to a local minimum,
independently initialized runs do not guarantee a monotonic
decrease in WCSS as $K$ increases. Furthermore, minimizing
WCSS does not guarantee a monotonic decrease in the maximum
block perturbation $\delta$.

For the cases considered in this work, convergence of the clustered block Jacobi preconditioner is observed to improve with increasing the number of clusters. This observation
demonstrates that increasing $K$ brings the clustered
operator closer to the baseline block-Jacobi operator
for the tested cases. The baseline is recovered
exactly in the singleton-cluster limit.
\subsubsection{Algorithmic Formulation}

To compress the element-local preconditioning operators, we implement a $K$-means++ initialization followed by Lloyd's iterative algorithm to minimize the global variance. Let $\mathcal{D} = \{\mathbf{x}_1, \mathbf{x}_2, \dots, \mathbf{x}_{n_{\text{eles}}}\}$ represent the set of flattened, vectorized inverse local Jacobians, where $\mathbf{x}_e = \text{vec}(\mathbf{D}_e^{-1})$. The algorithm partitions these vectors into $K$ distinct clusters $\mathcal{C} = \{C_1, C_2, \dots, C_K\}$ governed by representative cluster centroids $\mathcal{M} = \{\boldsymbol{\mu}_1, \boldsymbol{\mu}_2, \dots, \boldsymbol{\mu}_K\}$. The complete execution sequence is formalized in Algorithm \ref{alg:kmeans_precond}.

 The K-Means clustering is done using NVIDIA's cuML library  \cite{rapids_cuml}. Once the final element groupings are established, the centroid matrix $\boldsymbol{\mu}_k$ serves directly as the representative inverse block-Jacobian for its respective cluster. In the standard baseline configuration, the preconditioner application must execute an isolated matrix-vector multiplication ($\text{GEMV}$) independently for every single element, resulting in high memory traffic. By grouping elements into clusters, the application of the single representative matrix to all constituent vectors within that cluster can be consolidated into a dense, high-throughput batched matrix-matrix multiplication ($\text{GEMM}$). This mathematical transformation effectively converts a low-intensity, memory bandwidth-bound operation into a relatively high arithmetic-intensity operation on modern GPUs. Both the reduced-precision storage and the Jacobian clustering approaches will be analysed and evaluated in the subsequent sections of this paper.

\section{Adaptive Solver Control Framework}

The efficiency of implicit time integration depends strongly on the choice of Krylov solver tolerance, timestep size, and preconditioner quality. Tight Krylov tolerances increase the cost of each linear solve, while loose tolerances may degrade nonlinear convergence. Similarly, larger timesteps reduce the total number of timesteps required to reach a given physical time but typically increase the cost of the Newton--Krylov iterations. Furthermore, the effectiveness of a the frozen block-Jacobi preconditioner degrades if the time step changes drastically during the simulation. Since the optimal values of these parameters vary throughout a computation, fixed user-specified settings are generally suboptimal.

To address these challenges, a hierarchical adaptive control framework is employed. An inner controller continuously optimizes the Krylov solver tolerance, while an outer controller optimizes the timestep size to maximize simulation throughput. Towards this, the Bayesian optimization (BO) \cite{Shahriari,Jones_Schonlau_Welch_1998}
approach is used which can optimize costly objective functions to achieve the
global optimum with a few function evaluations. Both controllers employ Gaussian Process (GP) surrogate models to perform online BO.

\subsection{Krylov Tolerance Controller}
\label{sec:krylovcontrol}

The Krylov tolerance controller seeks to minimize the computational cost of the linear solves while maintaining robust nonlinear convergence. The optimization variable is the relative GMRES tolerance, denoted by $\tau$.

For each nonlinear solve, a cost metric is computed as

\begin{equation}
J(\tau)
=
\log_{10}
\left(
\frac{t_{\mathrm{wall}}}
{\gamma \Delta t}
\right)
+
\mathcal P,
\end{equation}

where $t_{\mathrm{wall}}$ denotes the wall-clock time required to complete the nonlinear solve, $\gamma\Delta t$ is the effective implicit timestep coefficient, and $\mathcal P$ is a penalty applied to failed nonlinear solves. The objective is to identify the tolerance that minimizes $J$.

A GP surrogate is used to model the relationship between Krylov tolerance and computational cost. During initialization, the controller performs a warmup phase in which tolerances spanning the interval $[\beta_{\min},\beta_{\max}]$ are evaluated, where $\beta_{\min}$ and $\beta_{\max}$ are user-specified tolerances. Each candidate tolerance is tested over a probe window consisting of multiple time steps and the median cost over the window is recorded. This averaging reduces the influence of noise arising from variations in nonlinear convergence behaviour.

Following the warmup phase, the GP model is used to estimate the Krylov tolerance that minimizes the predicted computational cost,

\begin{equation}
\beta^*
=
\arg\min_{\beta}
\hat{J}(\beta).
\end{equation}

The controller then enters an adaptive optimization phase consisting of alternating periods of exploitation and exploration. During exploitation, the current estimate $\beta^*$ is used for all nonlinear Newton solves. This allows the simulation to operate near the predicted optimum while minimizing the overhead associated with the optimization procedure. Periodically, the controller performs an exploratory probe to improve the GP model and verify that the current optimum remains valid. An exploratory tolerance is selected using a GP acquisition strategy that balances predicted performance against model uncertainty. The selected tolerance is then applied for a probe window consisting of multiple nonlinear solves, and the median observed cost is added to the GP training set.

Following each probe, the GP model is updated and a new optimal tolerance is estimated. The controller compares the newly predicted optimum with the previous optimum. If the optimum changes only slightly, the controller interprets this as evidence that the optimum has been identified with high confidence. In this case, the interval between exploratory probes is increased, allowing a larger fraction of the simulation to be performed using the current optimal tolerance and thereby reducing optimization overhead. Conversely, if the estimated optimum shifts significantly following a probe, the controller concludes that either additional exploration is required or that the underlying cost function has changed. The probing interval is therefore reduced, resulting in more frequent exploratory evaluations and faster adaptation.

As the optimization converges, the controller spends progressively longer periods exploiting the current optimum and performs exploratory probes less frequently. Consequently, the overhead associated with the optimization process decreases automatically. Because the conditioning of the implicit system depends on $\gamma\Delta t$, substantial changes in timestep size may alter the relationship between Krylov tolerance and solver performance. Consequently, the controller performs a reset whenever the operating timestep changes significantly or if the nonlinear Newton solve fails, allowing the GP model to re-evaluate the optimal tolerance under the new operating conditions.

\begin{algorithm}
\caption{Adaptive Krylov Tolerance Optimization}
\begin{algorithmic}[1]

\STATE Specify tolerance bounds $[\beta_{\min},\beta_{\max}]$
\STATE Generate logarithmically spaced warmup tolerances
\STATE Set initial probe interval $N_{\mathrm{probe}}$

\FOR{each warmup tolerance}
    \STATE Perform a probe window of $N_p$ nonlinear solves
    \STATE Compute the median cost $J$
    \STATE Add observation $(\beta,J)$ to the GP model
\ENDFOR

\STATE Compute
\[
\beta^*=\arg\min_{\beta}\hat J(\beta)
\]

\WHILE{simulation active}

    \STATE Store current optimum
    \[
    \beta^*_{\mathrm{old}} \gets \beta^*
    \]

    \STATE Perform production solves using $\beta^*_{\mathrm{old}}$

    \IF{probe interval reached}

        \STATE Select an exploratory tolerance $\beta_{\mathrm{probe}}$
        \STATE Perform a probe window of $N_p$ nonlinear solves
        \STATE Compute the median cost $J$
        \STATE Add observation $(\beta_{\mathrm{probe}},J)$ to the GP model

        \STATE Recompute
        \[
        \beta^*=\arg\min_{\beta}\hat J(\beta)
        \]

        \IF{$\log\left(\left|\frac{\beta^*}{\beta_{\mathrm{old}}^*}\right|\right) < \epsilon$}
            \STATE Increase $N_{\mathrm{probe}}$
            \COMMENT{optimum identified with high confidence}
        \ENDIF

    \ENDIF

    \IF{large change in $\gamma\Delta t$}
        \STATE Reset GP model
    \ENDIF

\ENDWHILE

\end{algorithmic}
\end{algorithm}

\subsection{Throughput-Based Timestep Controller}
\label{sec:timecontrol}
Once the Krylov tolerance controller reaches a stable operating point, a second controller is activated to optimize the timestep size. Delaying timestep optimization until the Krylov controller has settled prevents simultaneous adaptation of two strongly coupled parameters.

The objective of the timestep controller is to maximize the computational throughput subject to the desired non--linear tolerance,

\begin{equation}
T(\Delta t)
=
\frac{\Delta t}
{t_{\mathrm{wall}}},
\end{equation}

which represents the amount of physical time advanced per unit wall-clock time.

A second GP surrogate is used to model the relationship between timestep size and throughput. The controller begins by exploring timesteps surrounding the current operating point,

\begin{equation}
\left\{
\Delta t,\;
g\Delta t,\;
g^2\Delta t,\;
\frac{\Delta t}{g},\;
\frac{\Delta t}{g^2}
\right\},
\end{equation}

where $g>1$ is a user-defined growth factor and $\Delta t$ is the initial time-step.

Throughput measurements are accumulated over fixed sampling windows and used to update the GP model. After sufficient observations have been collected, the GP predicts the timestep that maximizes throughput,

\begin{equation}
\Delta t^*
=
\arg\max_{\Delta t}
\hat T(\Delta t).
\end{equation}
The timestep is adjusted toward $\Delta t^*$ subject to prescribed growth and reduction limits. Once the predicted optimum lies sufficiently close to the current timestep, the controller is considered settled and the corresponding throughput is stored as a reference throughput. The controller continuously monitors the achieved throughput. If throughput deteriorates over several consecutive sampling windows, exploration is resumed and the GP model is updated to identify a new optimum.

Since we are using frozen block-Jacobi preconditioner, the effectiveness of the preconditioner decreases with large changes in time step $\Delta t$. To detect such degradation automatically, a preconditioner drift monitor tracks the average number of Krylov iterations required per Newton iteration. For a sampling window, the mean Krylov iteration count is computed as

\begin{equation}
\bar{k}
=
\frac{N_{\mathrm{Krylov}}}
     {N_{\mathrm{Newton}}},
\end{equation}

where $N_{\mathrm{Krylov}}$ and $N_{\mathrm{Newton}}$ denote the total Krylov and Newton iterations accumulated during the sampling interval. Immediately following a preconditioner build, a baseline value $\bar{k}_0$ is established. The monitor evaluates the drift ratio

\begin{equation}
R
=
\frac{\bar{k}}
     {\bar{k}_0}.
\end{equation}

Persistent increases in $R$ indicate that the preconditioner no longer accurately represents the current Jacobian. The sensitivity of the detector is adjusted according to the mismatch between the current implicit timestep coefficient and the value used when the preconditioner was constructed,

\begin{equation}
\delta
=
\left|
\log_{10}
\left(
\frac{\gamma\Delta t}
     {(\gamma\Delta t)_{\mathrm{build}}}
\right)
\right|.
\end{equation}

When the drift ratio exceeds a prescribed threshold for a sufficient number of consecutive sampling windows, the preconditioner is invalidated and rebuilt. A new baseline is then established and monitoring resumes.

\begin{algorithm}
\caption{Adaptive Throughput-Based Timestep Control}
\begin{algorithmic}[1]

\STATE Wait until the Krylov tolerance controller settles
\STATE Initialize the timestep GP model
\STATE Evaluate exploratory timesteps
\[
\left\{
\Delta t,\;
g\Delta t,\;
g^2\Delta t,\;
\Delta t/g,\;
\Delta t/g^2
\right\}
\]

\WHILE{simulation active}

    \STATE Measure throughput
    \[
    T(\Delta t)=\frac{\Delta t}{t_{\mathrm{wall}}}
    \]

    \STATE Update the GP model with the measured throughput

    \STATE Compute the throughput-optimal timestep
    \[
    \Delta t^*
    =
    \arg\max_{\Delta t}
    \hat{T}(\Delta t)
    \]

    \STATE Adjust the timestep toward $\Delta t^*$

    \IF{$\Delta t^*$ is sufficiently close to the current timestep}
        \STATE Mark the controller as settled
        \STATE Record the achieved throughput as a reference value
    \ENDIF

    \IF{persistent throughput degradation is detected}
        \STATE Resume timestep exploration
        \STATE Re-estimate $\Delta t^*$
    \ENDIF

    \IF{preconditioner drift is detected}
        \STATE Rebuild the preconditioner
    \ENDIF

    \IF{the operating timestep changes significantly}
        \STATE Reset the Krylov tolerance controller
    \ENDIF

\ENDWHILE

\end{algorithmic}
\end{algorithm}

\section{Results}

This section evaluates the proposed implicit solver and the associated Jacobian compression strategy on three representative flow problems spanning increasing levels of complexity: the Taylor--Green vortex (TGV), the SD7003 wing, and the NACA0021 airfoil. The TGV case is first employed to verify temporal accuracy and quantify computational performance in a canonical unsteady turbulent flow. The SD7003 and NACA0021 configurations are subsequently used to assess the robustness and efficiency of the proposed approach for practical aerodynamic applications involving complex flow physics and large-scale simulations.

For all cases, comparisons are performed between the explicit baseline solver and the proposed implicit formulations. All simulations are carried out on a cluster with 80 Nvidia V100 GPUs in double precision arithmetic. Particular emphasis is placed on evaluating the impact of Jacobian compression using half-precision storage and the proposed K-Means clustering strategy on both solution accuracy and overall simulation cost.
\subsection{Taylor--Green Vortex}

The three-dimensional Taylor--Green vortex is employed as a benchmark problem for assessing both the temporal accuracy and computational performance of the proposed implicit solver. Owing to the simple initial and boundary conditions as well as the availability of well-established DNS solutions ~\cite{vanrees}, the TGV serves as an effective test case for evaluating numerical methods for under-resolved turbulent flows. The flow is initialized within a periodic cubic domain of side $L = 2\pi$ with the analytical velocity field defined as:
\begin{equation}
\begin{aligned}
u &= U_0 \sin\left(\frac{x}{L}\right) \cos\left(\frac{y}{L}\right) \cos\left(\frac{z}{L}\right), \\
v &= -U_0 \cos\left(\frac{x}{L}\right) \sin\left(\frac{y}{L}\right) \cos\left(\frac{z}{L}\right), \\
w &= 0, \\
p &= P_0 + \frac{\rho_0 U_0^2}{16} \left[\cos\left(\frac{2x}{L}\right) + \cos\left(\frac{2y}{L}\right)\right] \left[\cos\left(\frac{2z}{L}\right) + 2\right], \\
\rho &= \frac{p}{R T_0},
\end{aligned}
\end{equation}
where $T_0$ and $M_0$ are constants specified such that the Mach number $Ma$ = 0.1. We use a Reynolds number of $Re = 1600$ for the current work. The test case is run to a final time of $20 t_c$, where $t_c = L/U_0$. We use a mesh with 32 hexahedral elements each in x, y and z directions and a polynomial order of $\wp = 3$. In the present
work, a Rusanov Riemann solver \cite{Rusanov_1962} using the Davis wave speed \cite{Davis_1988a} is used to calculate the interelement inviscid flux. The simulations are carried out on 8 Nvidia V100 GPUs.

\subsubsection{Order of Accuracy}

We begin by establishing the formal temporal accuracy alongside the corresponding computational cost of the implicit integrators. ~\Cref{fig:orderofaccuracy} illustrates the temporal refinement study mapping the $L_2$ error norm in the kinetic energy dissipation rate against the time-step size $\Delta t$ on a log-log scale. The kinetic-energy for a computational domain of volume $\Omega$ is defined as
    \begin{equation}
 E_k = \frac{1}{\rho_0 \Omega} \int_{\Omega}\rho \mathbf{v} \cdot \mathbf{v} \, d\Omega,
\end{equation}
where $\mu$ is the dynamic molecular viscosity and $\mathbf{v}$ is the velocity vector. The dissipation rate $\epsilon$ is given by $-\frac{dE_k}{dt}$. We use four different temporal integration schemes for the evaluation of the order of accuracy, viz. the $2^{\text{nd}}$ order Trapezium rule, $2^{\text{nd}}$ order ESDIRK2(1)3L[2]SA~\cite{KennedyCarpenter2016} scheme, $3^{\text{rd}}$ order Kvaerno3(2)~\cite{Kvaerno2004} and the $4^{\text{th}}$ order ESDIRK4 ~\cite{Kennedy_Carpenter_2003} scheme. We use four different time steps $\Delta t = 10^{-1.3}, 10^{-1.6}, 10^{-1.9}$ and $10^{-2.2}$. For calculating the error in dissipation rate incurred by the implicit schemes, RK4 explicit scheme is used as the exact solution with the explicit time step $\Delta t$ being $10^{-4}$. For order of accuracy verification, we use double precision for preconditioning the Krylov vectors. As shown in \Cref{fig:orderofaccuracy}, all four schemes exhibit clean asymptotic convergence slopes matching their respective theoretical orders of accuracy ($\mathcal{O}(\Delta t^2)$, $\mathcal{O}(\Delta t^3)$ and $\mathcal{O}(\Delta t^4)$). 

\begin{figure}[]
    \centering
    \subfloat[Dissipation Rate at $\Delta t = 0.05$]{\label{fig:diss0.0125}
    \adjustbox{width=0.45\linewidth,valign=b}{{\begin{tikzpicture}
\begin{axis}[
    grid=both,
    grid style={line width=.1pt, draw=gray!10},
    major grid style={line width=.2pt, draw=gray!30},
    yticklabel style={/pgf/number format/fixed, /pgf/number format/precision=4},
    scaled y ticks=false,
    xlabel={Time},
    ylabel={Dissipation Rate Error},
    legend pos=north west,
]

\addplot[color=blue, thick] 
    table[x=dt, y=esdirk2, col sep=comma] {./data/tgv_results/dissipation_rate_imp_0.05.csv};

\addplot[color=red,  thick] 
    table[x=dt, y=kvaerno43, col sep=comma] {./data/tgv_results/dissipation_rate_imp_0.05.csv};

\addplot[color=black!60, thick] 
    table[x=dt, y=trapezium, col sep=comma] {./data/tgv_results/dissipation_rate_imp_0.05.csv};

\addplot[color=violet,  thick] 
    table[x=dt, y=esdirk4, col sep=comma] {./data/tgv_results/dissipation_rate_imp_0.05.csv};

\addplot[color=magenta,  thick] 
    table[x=dt, y=exp, col sep=comma] {./data/tgv_results/dissipation_rate_exp.csv};

\addplot[color=cyan, thick, only marks, mark=o, mark repeat=3] 
    table[x index=0, y index=1, col sep=comma] {./data/tgv_results/dns.csv};


    \end{axis}
\end{tikzpicture}}}
    }
    \subfloat[Dissipation Rate at $\Delta t = 0.0125$]{\label{fig:diss0.00625}
        \adjustbox{width=0.45\linewidth,valign=b}{{\begin{tikzpicture}
\begin{axis}[
    grid=both,
    grid style={line width=.1pt, draw=gray!10},
    major grid style={line width=.2pt, draw=gray!30},
    yticklabel style={/pgf/number format/fixed, /pgf/number format/precision=4},
    scaled y ticks=false,
    xlabel={Time ($\Delta t$)},
    ylabel={Dissipation Rate Error},
    legend pos=north west,
]

\addplot[color=blue, thick] 
    table[x=dt, y=esdirk2, col sep=comma] {./data/tgv_results/dissipation_rate_imp_0.0125.csv};
\label{plot:ESDIRK2}

\addplot[color=red,  thick] 
    table[x=dt, y=kvaerno43, col sep=comma] {./data/tgv_results/dissipation_rate_imp_0.0125.csv};
\label{plot:Kvaerno43}

\addplot[color=black!60, thick] 
    table[x=dt, y=trapezium, col sep=comma] {./data/tgv_results/dissipation_rate_imp_0.0125.csv};
\label{plot:Trapezium}

\addplot[color=violet,  thick] 
    table[x=dt, y=esdirk4, col sep=comma] {./data/tgv_results/dissipation_rate_imp_0.0125.csv};
\label{plot:ESDIRK4}

\addplot[color=magenta,  thick] 
    table[x=dt, y=exp, col sep=comma] {./data/tgv_results/dissipation_rate_exp.csv};
\label{plot:Explicit RK45}

\addplot[color=cyan, thick, only marks, mark=o, mark repeat=3] 
    table[x index=0, y index=1, col sep=comma] {./data/tgv_results/dns.csv};

\label{plot:DNS}


    \end{axis}
\end{tikzpicture}}}
    }
        \newline
    \caption{\label{fig:dissipation}Dissipation Rate vs Time for Taylor-Green Vortex
    \newline
    (ESDIRK2 \ref{plot:ESDIRK2}, ESDIRK4  \ref{plot:ESDIRK4}, Trapezium \ref{plot:Trapezium}, Explicit RK45 \ref{plot:Explicit RK45}, Kvaerno43\ref{plot:Kvaerno43}, DNS \cite{vanrees} \ref{plot:DNS})}
\end{figure}
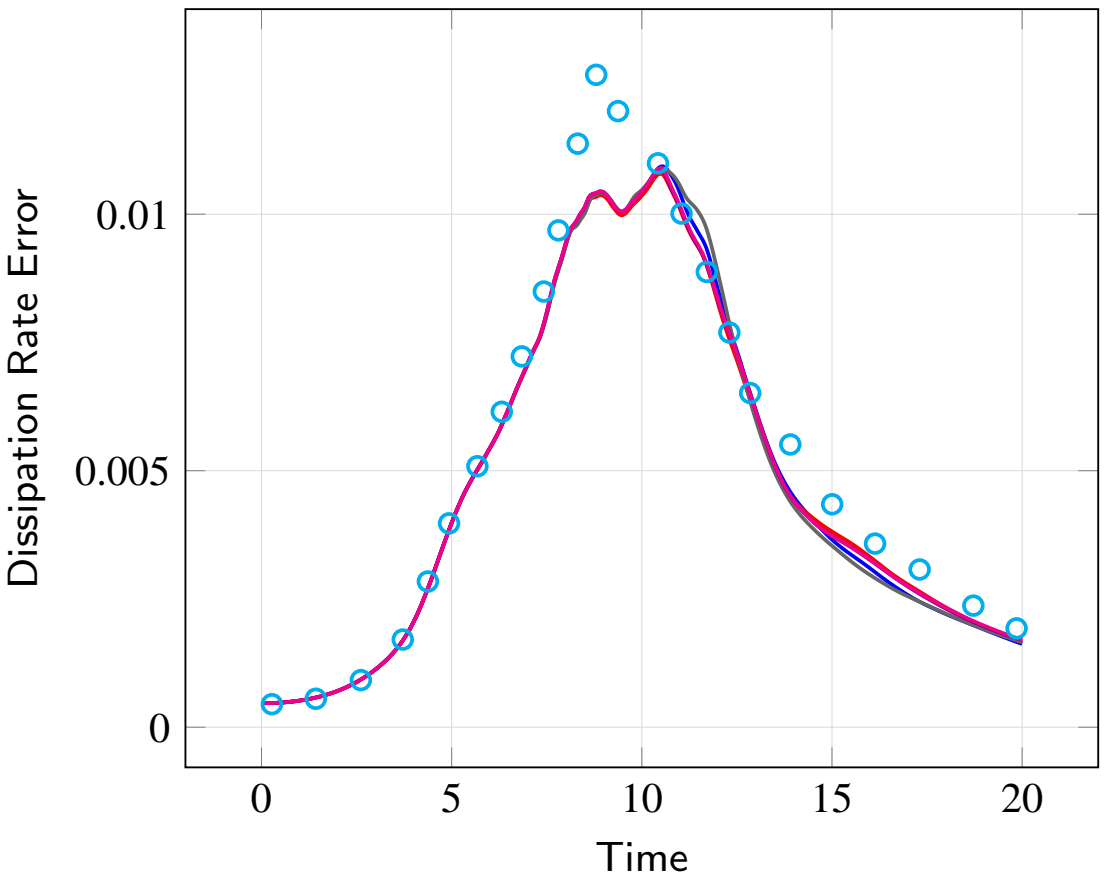
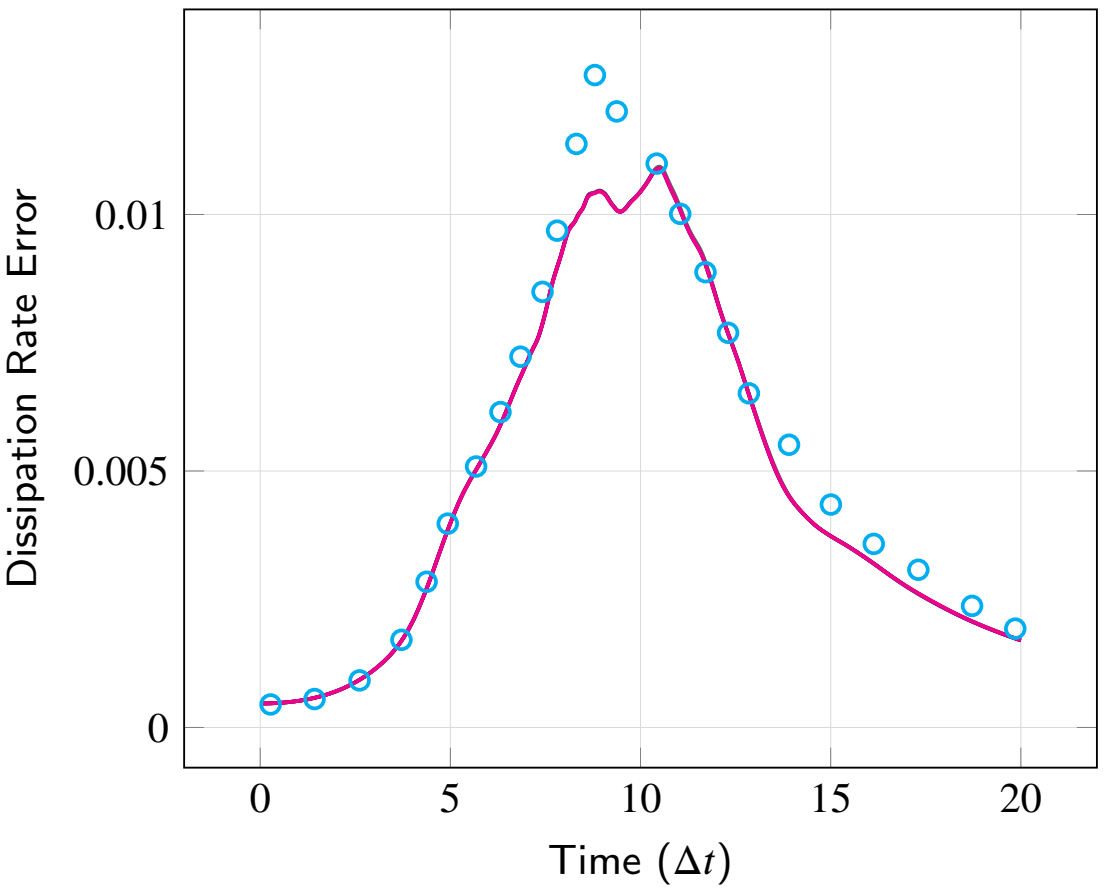

~\Cref{fig:walltime} monitors the corresponding total wall-clock time required by each scheme as a function of the time-step size $\Delta t$. Crucially, the multi-stage ESDIRK implementations (ESDIRK2, Kvaerno3(2), and ESDIRK4) heavily penalize execution speed. Because these schemes require solving a non-linear Newton--Krylov system at every implicit stage, their total computational footprint scales directly with stage count. Although the Trapezium Rule consistently delivers the lowest wall-clock time across the entire operational range, it also has the highest dissipation rate error amongst all the time--stepping schemes. We evaluate the wall--clock time of different time--stepping schemes for a fixed dissipation rate error of $\approx 10^{-5}$  in ~\Cref{tab:tgv_walltime_comparison}. Trapezium rule offers the lowest wall-clock time amongst all schemes, while the kvaerno32 scheme has the highest wall-clock time. Based on these findings, we propose using the single-stage Trapezium rule with a sufficiently small time--step for the rest of our simulations. ~\Cref{fig:dissipation} shows the dissipation rate for two different implicit scheme time--step sizes of $\Delta t = 0.05$ and $\Delta t = 0.0125$. We compare the results obtained with implicit schemes with the low-storage explicit RK4(3)5[2R+] scheme \cite{Kennedy_Carpenter_Lewis_2000} as well as the DNS results of Van Rees et. al. \cite{vanrees}. All the implicit schemes collapse to the same result as the explicit scheme for $\Delta t = 0.0125$. There is some discrepancy observed between the explicit RK45 and implicit schemes at $\Delta t = 0.05$, especially with the low--order schemes such as ESDIRK2 and Trapezium rule.
\begin{figure}[]
    \centering
    \subfloat[Order of Accuracy]{\label{fig:orderofaccuracy}
    \adjustbox{width=0.45\linewidth,valign=b}{{\begin{tikzpicture}
    \begin{loglogaxis}[
        xlabel={Time Step size ($\Delta t$)},
        ylabel={Dissipation Rate Error},
        xmin=0.004, xmax=0.15,
        ymin=1e-10, ymax=1e-3,
        grid=both,
        grid style={line width=.1pt, draw=gray!20},
        major grid style={line width=.2pt, draw=gray!40},
        legend pos=south east,
        mark size=2.5pt
    ]
    
    \addplot[thick, color=blue, mark=square*] table [x=dt, y=esdirk2, col sep=comma] {./data/tgv_results/order_accuracy.csv};
    \addlegendentry{ESDIRK2}
    
    \addplot[thick, color=red, mark=triangle*] table [x=dt, y=kvaerno43, col sep=comma] {./data/tgv_results/order_accuracy.csv};
    \addlegendentry{Kvaerno43}
    
    \addplot[thick, color=darkgray, mark=o] table [x=dt, y=trapezium, col sep=comma] {./data/tgv_results/order_accuracy.csv};
    \addlegendentry{Trapezium}
    
    \addplot[thick, color=violet, mark=diamond*] table [x=dt, y=esdirk4, col sep=comma] {./data/tgv_results/order_accuracy.csv};
    \addlegendentry{ESDIRK4}
    
    \end{loglogaxis}
\end{tikzpicture}}}
    }
    \subfloat[Wall-Time]{\label{fig:walltime}
        \adjustbox{width=0.45\linewidth,valign=b}{{\begin{tikzpicture}
    \begin{loglogaxis}[
        xlabel={Time Step size ($\Delta t$)},
        ylabel={Wall-Time (seconds)},
        xmin=0.004, xmax=0.15,
        ymin=100, ymax=2000,
        grid=both,
        grid style={line width=.1pt, draw=gray!20},
        major grid style={line width=.2pt, draw=gray!40},
        legend pos=south west,
        legend cell align={left},
        mark size=2.5pt
    ]
    
    \addplot[thick, color=blue, mark=square*] table [x=dt, y=esdirk2, col sep=comma] {./data/tgv_results/wall_time.csv};
    \addlegendentry{ESDIRK2}
    
    \addplot[thick, color=red, mark=triangle*] table [x=dt, y=kvaerno43, col sep=comma] {./data/tgv_results/wall_time.csv};
    \addlegendentry{Kvaerno43}
    
    \addplot[thick, color=darkgray, mark=o] table [x=dt, y=trapezium, col sep=comma] {./data/tgv_results/wall_time.csv};
    \addlegendentry{Trapezium}
    
    \addplot[thick, color=violet, mark=diamond*] table [x=dt, y=esdirk4, col sep=comma] {./data/tgv_results/wall_time.csv};
    \addlegendentry{ESDIRK4}
    
    \end{loglogaxis}
\end{tikzpicture}}}
        }
        \newline
    \caption{\label{fig:time compare}Comparison of order of accuracy and wall-time for different time-stepping schemes}
\end{figure}
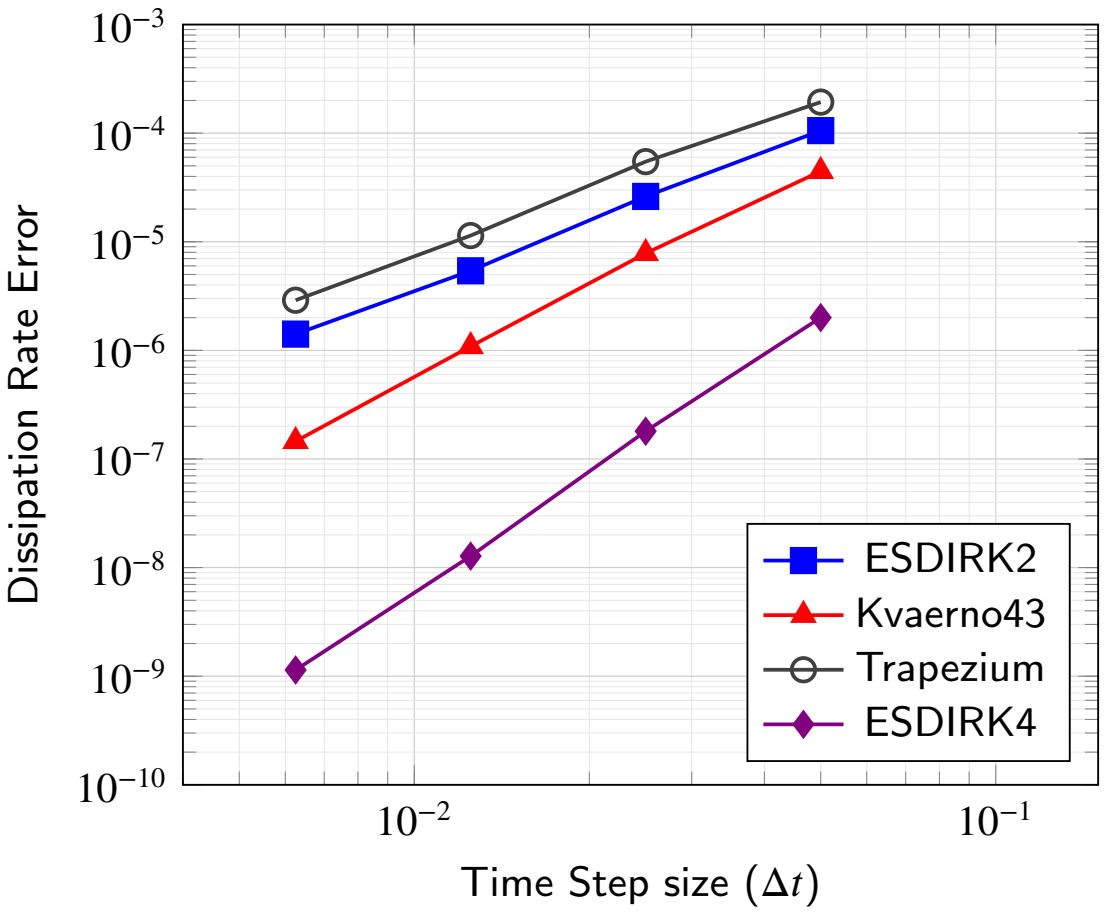
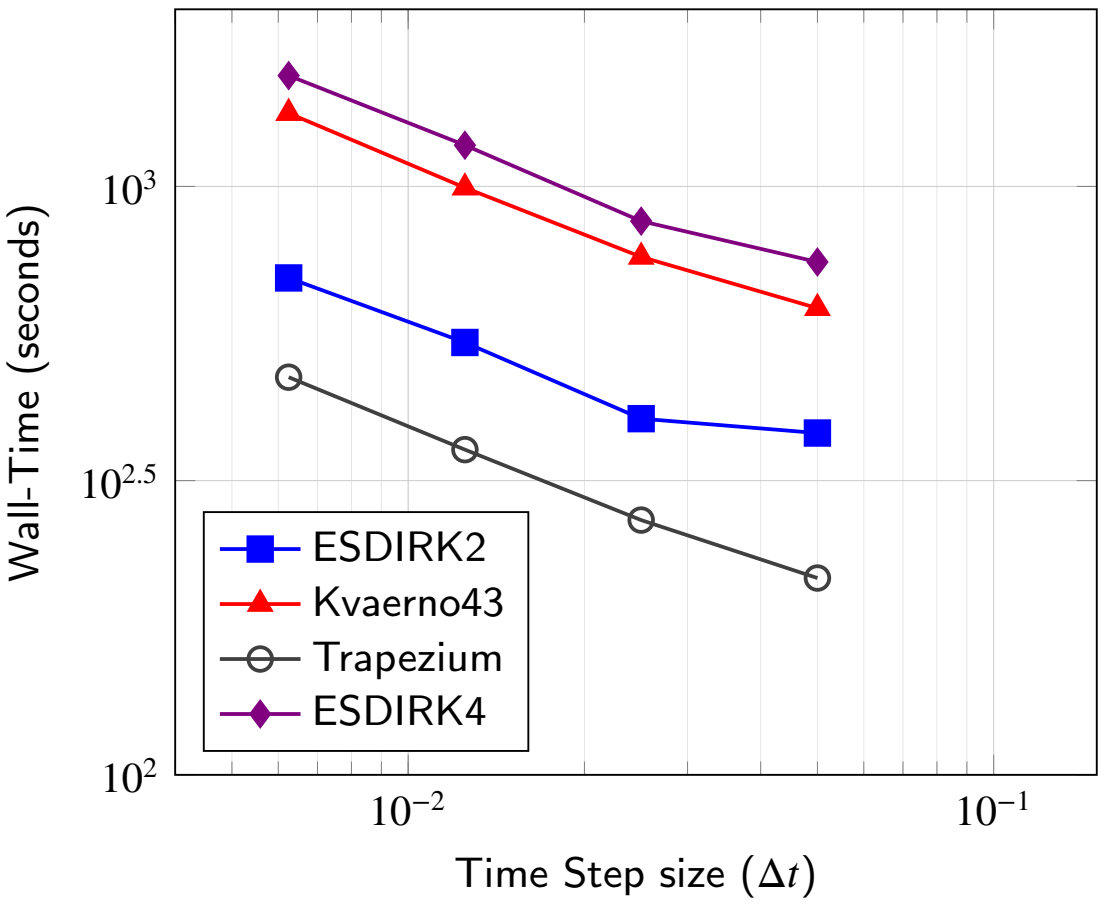

\begin{table}[]
\centering
\caption{Comparison of total wall-clock execution time and speedup factors for dissipation rate error of $\approx 10^{-5}$}
\label{tab:tgv_walltime_comparison}
\begin{tabular}{llccc}
\toprule
Temporal Scheme & Type & $\Delta t$ &Total Wall-Time (s) &Speedup ($T / T_{\text{Trapezium}}$) \\
\midrule
Trapezium Rule & Implicit (Single-Stage) &  0.0116  & 366 &$1\times$ \\
ESDIRK4  & Implicit (Multi-Stage)  & 0.077 & 655 & $1.78\times$ \\
ESDIRK2  & Implicit (Multi-Stage)  & 0.016  & 480 & $1.31\times$ \\
Kvaerno43 & Implicit (Multi-Stage)  &  0.0275 & 868 & $2.3\times$ \\
\bottomrule
\end{tabular}
\end{table}

\subsubsection{Adaptive Controller Performance}

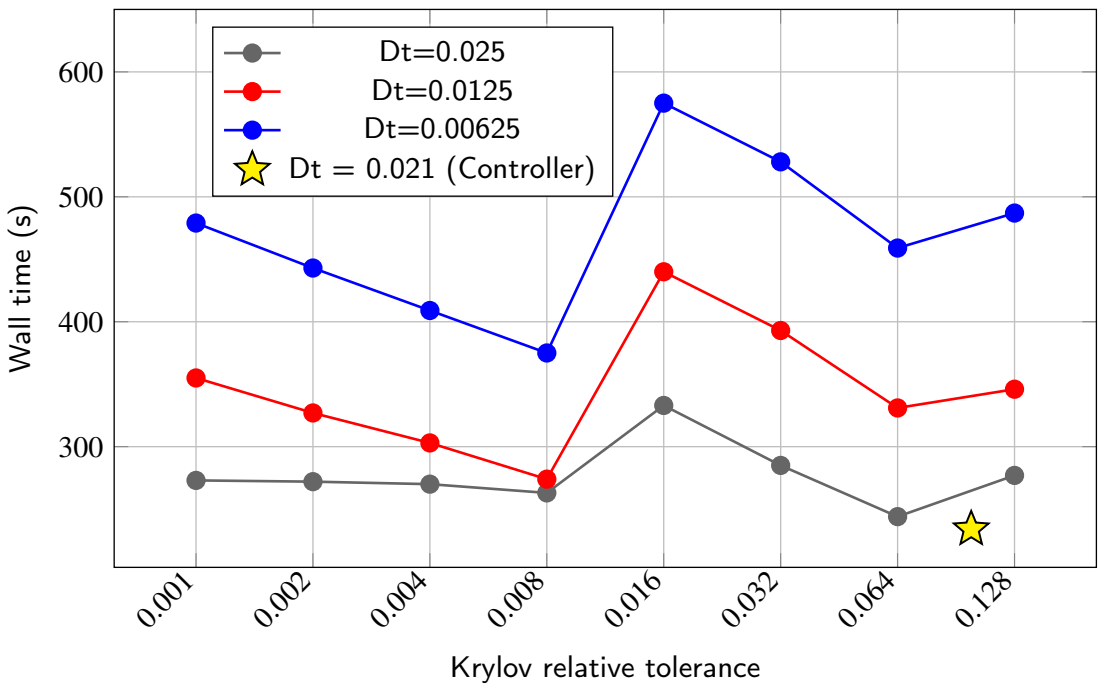
\begin{figure}
    \centering
    {
    \adjustbox{width=0.45\linewidth,valign=b}{{\usetikzlibrary{shapes.geometric}
\begin{tikzpicture}
    \begin{semilogxaxis}[
        width=12cm,
        height=7.5cm,
        xlabel={Krylov relative tolerance},
        ylabel={Wall time (s)},
        grid=major,
        xtick={
            0.001,0.002,0.004,0.008,
            0.016,0.032,0.064,0.128
        },
        ymax=650,
        xticklabels={
            $0.001$,$0.002$,$0.004$,$0.008$,
            $0.016$,$0.032$,$0.064$,$0.128$
        },
        x tick label style={
            rotate=45,
            anchor=east
        },
        legend style={
        at={(axis cs:0.0011,500)},
        anchor=south west,
        draw=black,
        fill=white
    }
    ]

        \addplot[
            black!60,
            thick,
            mark=*,
            mark size=2.5pt
        ]
        table[
            x=krylov_rtol,
            y=dt_0.025_walltime_seconds,
            col sep=comma
        ]{./data/tgv_results/walltime_vs_rtol_summary.csv};
            \addlegendentry{Dt=0.025}

        \addplot[
            red,
            thick,
            mark=*,
            mark size=2.5pt
        ]
        table[
            x=krylov_rtol,
            y=dt_0.0125_walltime_seconds,
            col sep=comma
        ]{./data/tgv_results/walltime_vs_rtol_summary.csv};
        \addlegendentry{Dt=0.0125}

        \addplot[
            blue,
            thick,
            mark=*,
            mark size=2.5pt
        ]
        table[
            x=krylov_rtol,
            y=dt_0.00625_walltime_seconds,
            col sep=comma
        ]{./data/tgv_results/walltime_vs_rtol_summary.csv};
        \addlegendentry{Dt=0.00625}



        \tikzset{
            controller star/.style={
                star,
                star points=5,
                star point ratio=2.25,
                minimum size=11pt,
                inner sep=0pt,
                fill=yellow,
                draw=black,
                line width=0.6pt
            }
        }
        \node[controller star] at (axis cs:0.099,234) {};
        \addlegendimage{
            legend image code/.code={
                \node[controller star] at (0.3cm,0cm) {};
            }
        }
        \addlegendentry{Dt = 0.021 (Controller)}

    \end{semilogxaxis}
\end{tikzpicture}}}
    }
    \caption{\label{fig:rod_wallpsd} Wall--time vs Krylov Relative Tolerance for 3 different time--step sizes for the Taylor--Green Vortex case}
    \label{fig:walltime-vs-krylov-rtol}
\end{figure}

To assess the effectiveness of the adaptive controller, simulations were
performed using three fixed time-step sizes, with the Krylov relative tolerance
varied systematically for each time step. We use double--precision Block-Jacobi preconditioning for this study. The resulting wall times are shown
in ~\Cref{fig:walltime-vs-krylov-rtol}. These results provide a hand-tuned
performance envelope against which the controller-selected configuration can
be compared. The best wall--time is obtained at $\Delta t=0.025$ and a Krylov tolerance of 0.064. The adaptive controller framework selected $\Delta t = 0.021$ and a Krylov relative tolerance of
approximately $0.099$, indicated by the star in
Fig.~\ref{fig:walltime-vs-krylov-rtol}. The resulting wall time is below the minimum obtained through the parameter sweep. This demonstrates
that the controller identifies an optimal combination of time-step size and
Krylov tolerance without requiring manual tuning. Although larger time steps can potentially reduce the computational cost,
tests with $\Delta t > 0.025$ exhibited a significant increase in the
temporal-discretization error compared to the explicit schemes. Consequently, the maximum time step permitted
by the controller was set to $\Delta t_{\max} = 0.025$. This constraint ensures that the controller optimizes computational performance
only over the range in which the required temporal accuracy is maintained. \Cref{tab:adaptivecontroller} compares the wall-clock time and Newton–GMRES parameters selected by the adaptive controller with those corresponding to the optimal time step identified through a manual parameter sweep.
\begin{table}[htbp]
\centering
\caption{Comparison between best manual tuning parameters and adaptive controller framework}
\label{tab:adaptivecontroller}
\begin{tabular}{lccccc}
\toprule
Controller & $\Delta t$ & Average Newton-GMRES/ $\Delta t$ & Krylov Tolerance & Wall-Time (s) \\
\midrule
 Manual & 0.025 & 69 & 0.064 & 244 \\
Adaptive & 0.021 & 57 & 0.099 & 234 \\
\bottomrule
\end{tabular}
\end{table}

\subsubsection{Performance Assessment of Preconditioning Strategies}

Having identified the Trapezium Rule as the most efficient temporal integrator, we next assess the computational performance of the proposed K-Means-based block-Jacobi preconditioner. The adaptive solver framework is employed to determine the optimal time-step size, $\Delta t$, and Krylov tolerance. The K-Means based approach is compared against two conventional configurations: a full double-precision (FP64) block-Jacobi preconditioner and a half-precision (FP16) block-Jacobi preconditioner designed to alleviate memory-bandwidth limitations. For the K-Means configuration considered here, a single mean preconditioner is shared by all elements in the mesh.

\begin{figure}
    \centering
    {{\begin{tikzpicture}
\begin{axis}[
    ybar stacked,
    width=12cm,
    height=7cm,
    bar width=14pt,
    symbolic x coords={Double Precision, Half Precision, KMeans Clustering},
    xtick=data,
    ymin=0,
    enlarge x limits=0.2,
    ylabel={Time in seconds},
    legend style={
        at={(0.98,0.98)},   
        anchor=north east,
        draw=black,
        fill=white,
        font=\small
    },
    bar width=40pt,
]

\addplot coordinates {
    (Double Precision,100) (Half Precision,92) (KMeans Clustering,93)
};

\addplot coordinates {
    (Double Precision,126) (Half Precision,39) (KMeans Clustering,14)
};

\addplot coordinates {
    (Double Precision,3) (Half Precision,2) (KMeans Clustering,44)
};

\legend{Newton-GMRES Time, Preconditioning time, Setup Time}

\end{axis}
\end{tikzpicture}}}%
    \caption{Time spent in preconditioning and Newton-GMRES iterations for all preconditioning techniques}
    \label{fig:preccol}
\end{figure}
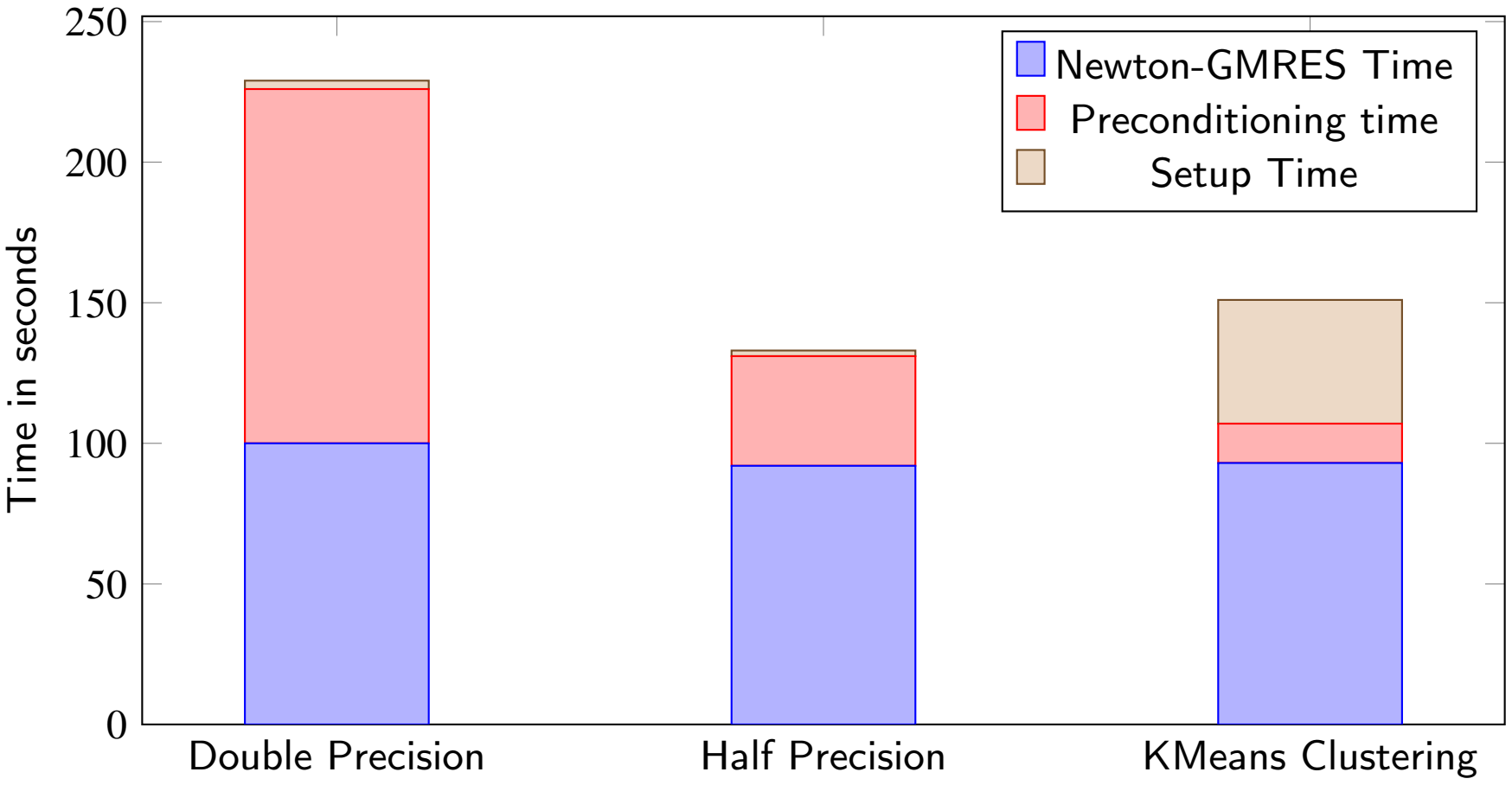

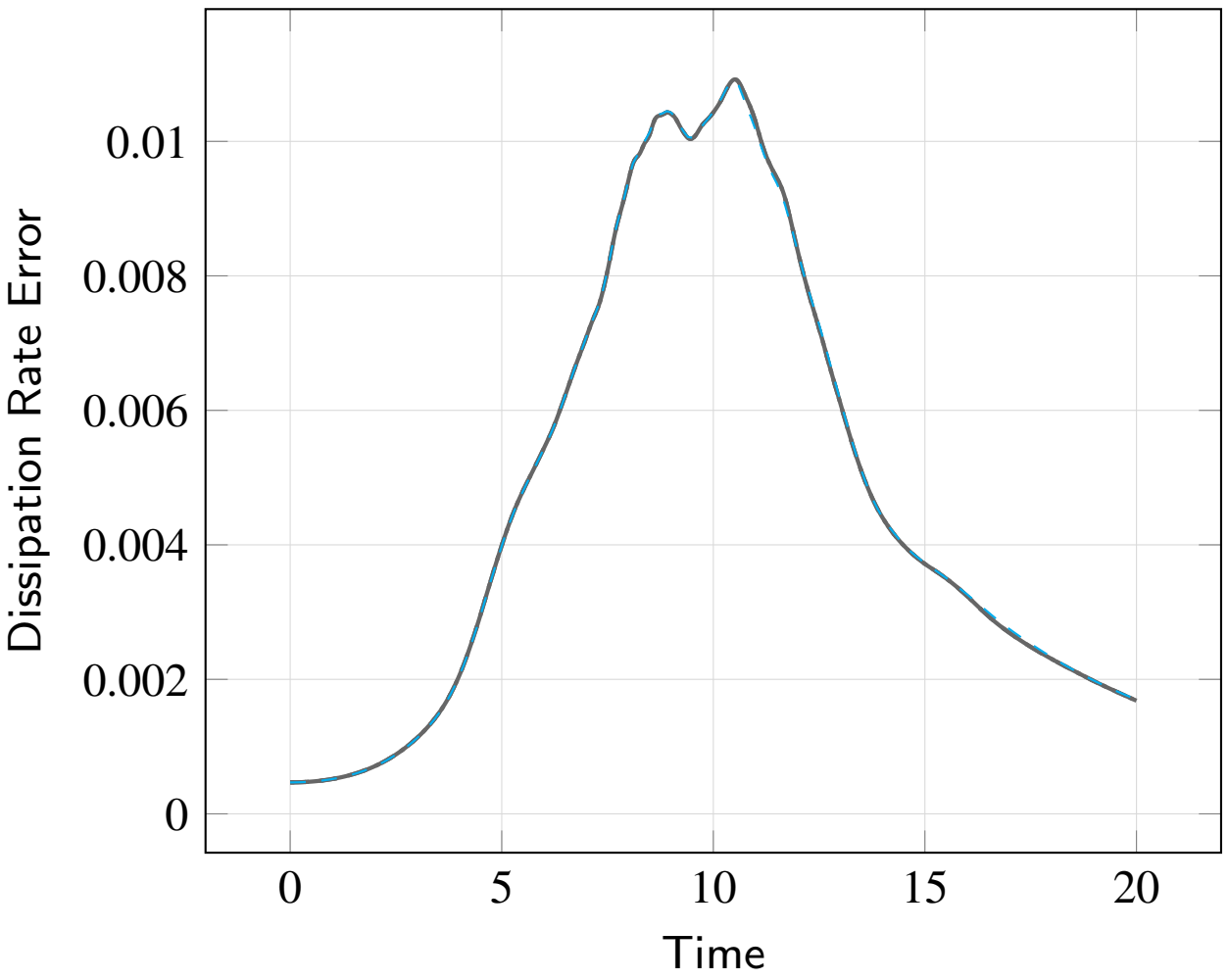
\begin{figure}
    \centering
    {{\begin{tikzpicture}
\begin{axis}[
    grid=both,
    grid style={line width=.1pt, draw=gray!10},
    major grid style={line width=.2pt, draw=gray!30},
    yticklabel style={/pgf/number format/fixed, /pgf/number format/precision=4},
    scaled y ticks=false,
    xlabel={Time },
    ylabel={Dissipation Rate Error},
    legend cell align={left},
    legend style={font=\small, at={(axis cs:4.9, 0)},anchor=south west,draw=none}
]

\addplot[color=black!60, thick, dashed] 
    table[x=t, y expr=\thisrow{int-enst} * 2.5196511275937104e-06, col sep=comma] {./data/tgv_results/integral_trapezium_dtadapt_half.csv};
\label{plot:Half Precision}

\addplot[color=black!60,  thick, dotted] 
    table[x=t, y expr=\thisrow{int-enst} * 2.5196511275937104e-06, col sep=comma] {./data/tgv_results/integral_trapezium_dtadapt_double.csv};
\label{plot:Double Precision}

\addplot[color=black!60, thick] 
    table[x=t, y expr=\thisrow{int-enst} * 2.5196511275937104e-06, col sep=comma] {./data/tgv_results/integral_trapezium_dtadapt_kms.csv};
\label{plot:Kmeans}





\addplot[color=cyan, dashed] 
    table[x=dt, y=exp, col sep=comma] {./data/tgv_results/dissipation_rate_exp.csv};

\label{plot:explicit}

    \end{axis}
\end{tikzpicture}}}%
    \caption{Comparison of Dissipation Rate for three different preconditioning techniques
    \newline
    (Half Precision, $\Delta t = 0.023$ \ref{plot:Half Precision}, 
    Double Precision, $\Delta t = 0.021$\ref{plot:Double Precision},
    Kmeans Clustering, $\Delta t = 0.023$ 
    \ref{plot:Kmeans}, 
    Explicit RK45, $\Delta t = 9$e$-4$,
    \ref{plot:explicit})}
    \label{fig:precdiss}
\end{figure}

Table~\ref{tab:preconditioner_walltime} reports the average number of Newton iterations per time step, the average number of GMRES iterations per Newton iteration, the total wall-clock time, and the speedup relative to the explicit RK45 scheme. The FP16 block-Jacobi and K-Means-based preconditioners achieve speedups of approximately $1.75\times$ and $1.5\times$, respectively over the explicit scheme. In contrast, the full FP64 block-Jacobi preconditioner provides no overall speedup relative to RK45. All three preconditioning strategies require approximately the same numbers of Newton and GMRES iterations, indicating that neither reduced precision nor clustering leads to a noticeable degradation in nonlinear or linear convergence. \Cref{fig:preccol} presents a breakdown of the time spent applying the preconditioner and performing the remaining Newton--GMRES operations for the three configurations. Relative to the FP64 baseline, the FP16 formulation reduces the preconditioner-application time by approximately a factor of three, while the K-Means-based strategy achieves an approximately eightfold reduction. Importantly, the time associated with the remaining Newton--GMRES operations is nearly identical across the three configurations, consistent with their comparable convergence behaviour. \Cref{sec:timegmres} presents the GPU execution-time breakdown for 58 GMRES
iterations using preconditioning with K-means clustering. Dot products
account for approximately 23\% of the total time, while the \texttt{axnpby}
kernels, which perform vector additions during Arnoldi iteration, account
for approximately 25\%. RHS evaluations involve computing the flux
divergence required to evaluate the matrix--vector products and constitute
the largest contribution, at approximately 36\%. Applying the preconditioner
accounts for approximately 13\% of the total time, with the remaining 2\%
spent in reduction kernels for evaluating the norms used in GMRES iterations.
For the K-Means-based approach, a significant fraction of the total wall-clock time is associated with evaluating the element-local Jacobians and applying the K-Means algorithm to the inverse Jacobians. This setup cost is expected to become progressively less significant in longer simulations requiring a larger number of flow passes. Moreover, as the polynomial order $\wp$ increases, the computational and storage costs associated with the local block-Jacobi matrices grow rapidly, scaling as
$\mathcal{O}\bigl((\wp+1)^6\bigr)$. Increasing either the number of elements or the polynomial order therefore increases the relative cost of preconditioner application. Consequently, the substantial reduction in application time provided by the K-Means-based strategy is expected to yield increasingly pronounced overall savings for larger meshes and higher polynomial orders. Finally, \Cref{fig:precdiss} compares the dissipation rates obtained using the three preconditioning strategies. The curves overlap throughout the simulation, demonstrating that all three approaches predict the same dissipation rate and that the proposed approximations do not alter the computed solution.
\begin{table}[htbp]
\centering
\caption{Wall-clock Time comparing preconditioning strategies (Newton tolerance = 1e-2 and Krylov Tolerance = 1e-3)}
\label{tab:preconditioner_walltime}
\begin{tabular}{lcccc}
\toprule
Preconditioning & $\Delta t$ & Newton-GMRES/ $\Delta t$ & Wall-Time (s) & Speedup \\
\midrule
Double-Precision (FP64) Block-Jacobi & 0.021 & 57 & $234$ & 1.00$\times$ \\
 Half-Precision (FP16) Block-Jacobi & 0.023 & 58 & $133$ & 1.75$\times$ \\
K-Means Clustered Block-Jacobi &0.023 & 58 & $155 $ & 1.5$\times$ \\
Explicit RK45 & 9e-4& - & 232 & 1.00$\times$\\
\bottomrule
\end{tabular}
\end{table}

\subsection{SD7003 airfoil}

To validate the proposed implicit framework on a complex aerodynamic problem involving boundary layer physics, we investigate the turbulent flow over an SD7003 airfoil. This case provides a rigorous benchmark for assessing the stability and efficiency of the K-Means clustered block-Jacobi preconditioner.
The simulation is conducted at a chord-based Reynolds number of $Re = 60,000$, a free-stream Mach number of $M_\infty = 0.2$, and an angle of attack of $\alpha = 8^\circ$. Given the low Mach number configuration, a constant molecular viscosity model is utilized with a specific heat ratio of $\gamma = 1.4$ and a Prandtl number of $Pr = 0.72$. This specific flow regime is well-documented in the literature \cite{Garmann_Visbal_2011, Visbal_Gordnier_Galbraith_2010, Vermeire_Witherden_Vincent_2017} for examining the capacity of numerical solvers to capture laminar separation and the subsequent transition to turbulence within a localized separation bubble on the suction surface.

\begin{figure*}
    \centering
    {\includegraphics[width=0.5\textwidth]{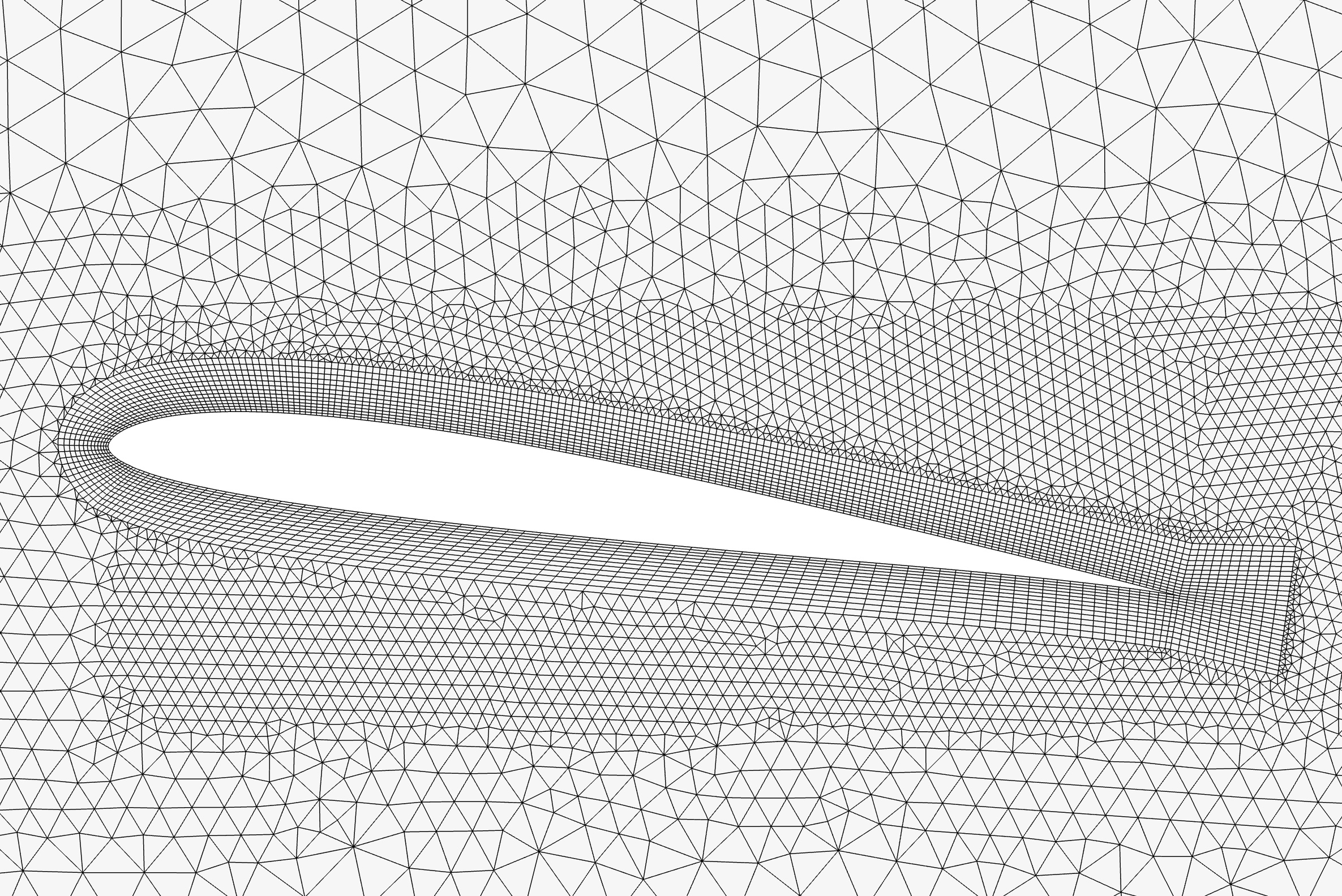}}%
    \caption{SD7003 Mesh with 169,000 prisms and 44,000 hexes}
    \label{fig:sd7003mesh}
\end{figure*}

The spatial discretization is achieved within the PyFR solver using a $\wp = 4$ polynomial approximation. To stabilize the solver against under-resolved turbulent fluctuations and grid-aliasing errors without introducing excessive numerical dissipation, an $11^{th}$order anti-aliasing quadrature rule \cite{Spiegel_Huynh_DeBonis_2015} is deployed for the evaluation of volume flux. The fluid domain is enclosed by far-field boundaries located $10c$ upstream, above and below the profile and extends $20c$ into the wake region, where $c$ denotes the nominal chord length. The spanwise extrusion is set to $0.2c$.The hybrid, mixed unstructured grid is carefully tailored to handle the differing length scales of the flow field. \Cref{fig:sd7003mesh} shows the mesh used for simulating the SD7003 airfoil in PyFR. It consists of 44,000 hexahedral elements elements tightly packed within the boundary layer region to handle steep normal velocity gradients, transitioning into 169,000 prismatic elements deployed in the refined wake region and farfield to accurately track shedding structures. The simulations are carried out using 20 Nvidia V100 GPUs.

The governing compressible Navier-Stokes equations are supplemented with adiabatic no-slip conditions along the airfoil surface and characteristic Riemann invariant conditions at the far-field boundaries. Temporally, the system is advanced using the second-order implicit Trapezium Rule coupled with a matrix-free Jacobian-Free Newton-Krylov (JFNK) solver loop. The inner linear system is solved via GMRES. For preconditioning, we use half-precision preconditioning and K-Means clustering and evaluate the accuracy and efficiency of both approaches. For K-Means clustering, we use an average cluster size of 100 elements per cluster. The throughput based time-step controller (\cref{sec:timecontrol}) is used to predict an optimal time-step and the Krylov-tolerance controller explained in \cref{sec:krylovcontrol} is used to solve the inner linear system to an optimal tolerance. The outer non-linear system is solved to a relative tolerance of 1e--2. We compare the results obtained with implicit time-stepping with RK45 explicit time-stepping run with PI controller. Interfacial fluxes are evaluated via a Rusanov-type solver alongside an LDG formulation for the viscous fluxes. Aerodynamic and solver statistics are subsequently accumulated and spanwise-averaged over an additional window of $200t_c$.

\begin{figure*}
    \centering
    {\includegraphics[width=0.8\textwidth]{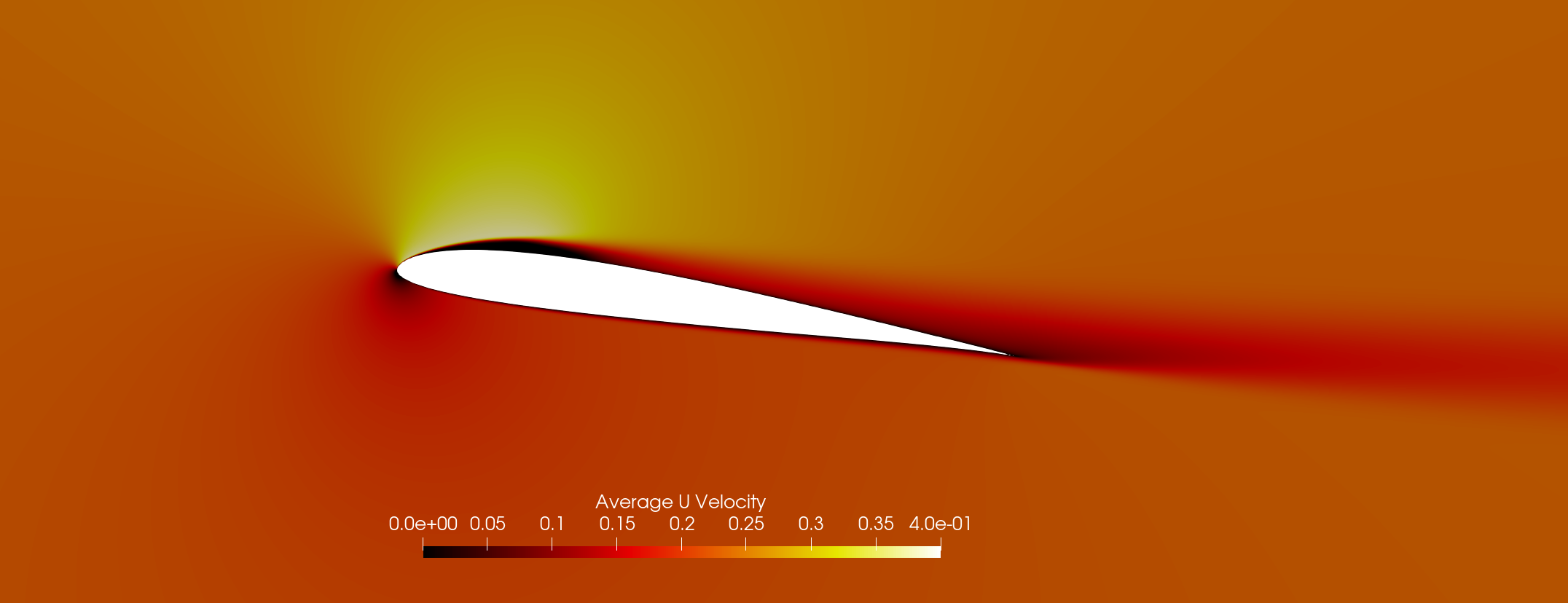}}%
    \caption{Time-averaged streamwise velocity profile over the SD7003 test case at mid-span plane obtained using implicit time-stepping}
    \label{fig:sd7003uavg}
\end{figure*}

\begin{figure}
    \centering
    {{\begin{tikzpicture}
\begin{axis}[
    grid=both,
    grid style={line width=.1pt, draw=gray!10},
    major grid style={line width=.2pt, draw=gray!30},
    yticklabel style={/pgf/number format/fixed, /pgf/number format/precision=4},
    scaled y ticks=false,
    xlabel={$x/C$},
    ylabel={$-C_p$}
]

\addplot[color=magenta, thick] 
    table[x=x, y=exptop, col sep=comma] {./data/sd7003_results/cp_sd7003.csv};
\addlegendentry{Explicit RK45}

\addplot[color=magenta, thick, forget plot] 
    table[x=x, y=expbot, col sep=comma] {./data/sd7003_results/cp_sd7003.csv};

\addplot[color=black!60, thick, dashed] 
    table[x=x, y=halftop, col sep=comma] {./data/sd7003_results/cp_sd7003.csv};
\addlegendentry{Half precision}

\addplot[color=black!60, thick, dashed, forget plot] 
    table[x=x, y=halfbot, col sep=comma] {./data/sd7003_results/cp_sd7003.csv};

\addplot[color=black!60, thick] 
    table[x=x, y=kmstop, col sep=comma] {./data/sd7003_results/cp_sd7003.csv};
\addlegendentry{KMeans clustering}

\addplot[color=black!60, thick, forget plot] 
    table[x=x, y=kmsbot, col sep=comma] {./data/sd7003_results/cp_sd7003.csv};

\addplot[color=cyan, thick, dashed] 
    table[x index=0, y index=1, col sep=comma] {./data/sd7003_results/garmann_top.csv};
\addlegendentry{Garmann et al.~\cite{Garmann_Visbal_2011}}

\addplot[color=cyan, thick, dashed, forget plot] 
    table[x index=0, y index=1, col sep=comma] {./data/sd7003_results/garmann_bot.csv};

\end{axis}
\end{tikzpicture}}}%
    \caption{Average Pressure Coefficient $C_p$ as a function of $x/C$ for SD7003 airfoil}
    \label{fig:sd7003cp}
\end{figure}
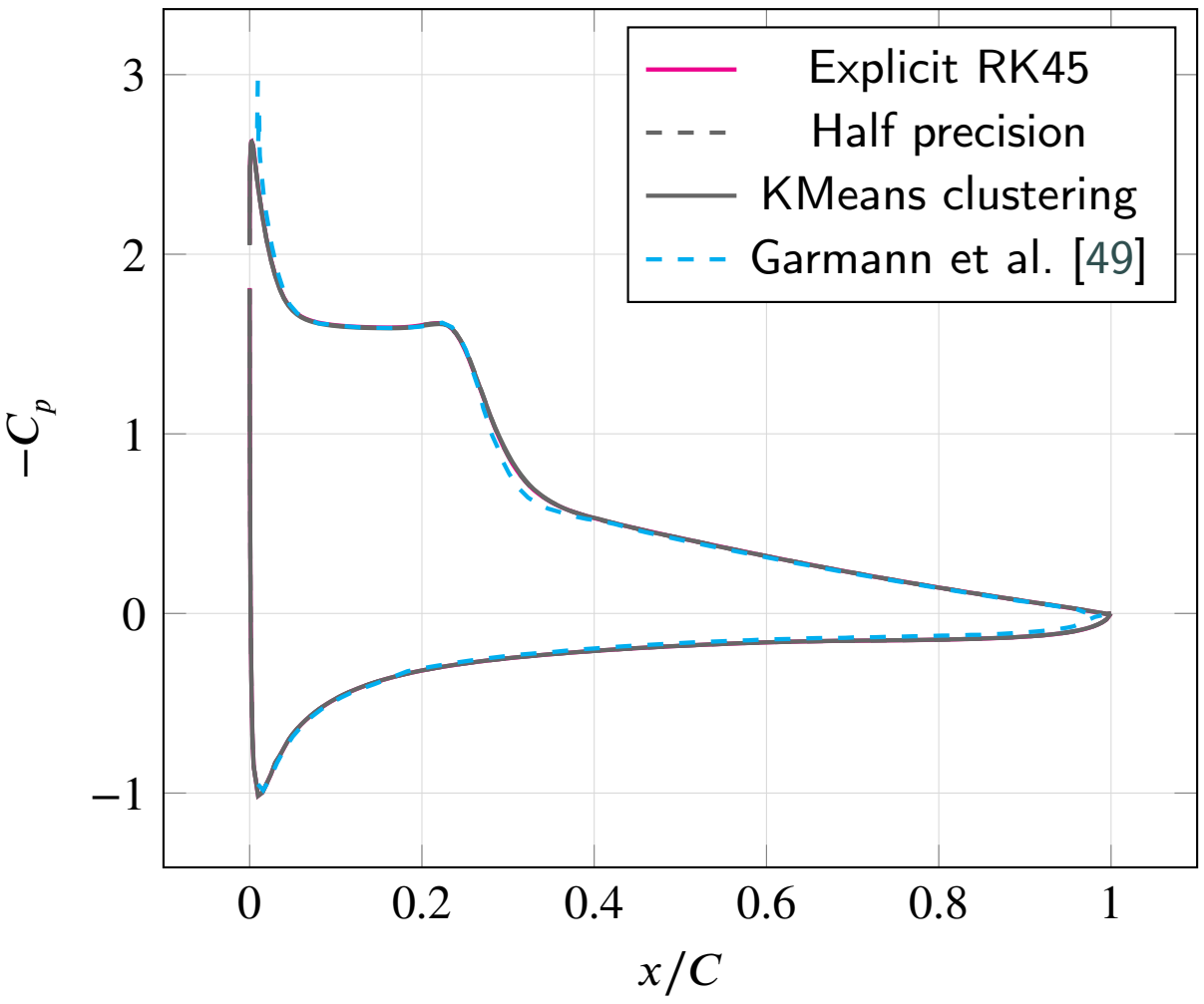

\Cref{fig:sd7003uavg} shows the time-averaged streamwise velocity profile over the SD7003 test case obtained with implicit time-stepping. \Cref{tab:sd7003wtime} shows the tolerances used for the implicit time stepping framework as well as the wall-time comparisons between the implicit and explicit time-stepping schemes in PyFR. The implicit time--step is $40\times$ that of the explicit RK45 time--step. For the implicit framework, we have 1 Newton iteration per time--step and 16 GMRES iterations per Newton Iteration. Using implicit time-stepping with half-precision preconditioning offers a speedup of $1.35\times$ compared to explicit time stepping, while using K-Means clustering offers a speedup of $\approx 3\times$ compared to explicit time--stepping. \Cref{tab:sd7003clcd} represents the aerodynamic coefficients for the explicit and implicit framework in PyFR. For the lift coefficient, we see an error of $0.6\%$ in implicit time-stepping while an error of $0.5\%$ is seen with explicit time--stepping. PyFR predicts a constant error of $2\%$ for drag coefficient with respect to the results of Beck et. al.  \cite{Beck_Bolemann_Flad_Frank_Gassner_Hindenlang_Munz_2014a}. \Cref{fig:sd7003cp} represents the average coefficient of pressure $C_p$ over the airfoil surface for explicit and implicit time-stepping in PyFR. All PyFR results collapse to the same value of pressure coefficient over the airfoil. There is a slight discrepancy between all the PyFR results and Garmann et. al. \cite{Garmann_Visbal_2011} results at the airfoil leading edge. 

\begin{table}[htbp]
\centering
\caption{Solver convergence metrics, temporal step properties, and linear tolerances for the SD7003 airfoil}
\label{tab:sd7003wtime}
\begin{tabular}{lcccccc}
\toprule
Scheme & $\Delta t$ & Krylov Tol & Newton Tol & Newton-GMRES/$\Delta t$ & Wall-Time 2.5$t_c$(s) & Speedup \\
\midrule
Explicit RK45 & 1.2e-4 & - & - & - & 3110 & 1.0$\times$ \\
\addlinespace
\\
Half-Precision &4.2e-3 & 0.19 & 0.01 & 16 & 2276 & 1.4$\times$ \\
K-Means & 5e-3 & 0.19 & 0.01 & 16 &  1067 & 2.9$\times$ \\
\bottomrule
\end{tabular}
\end{table}

\begin{table}[htbp]
\centering
\caption{Comparison of time-averaged lift and drag coefficients for the SD7003 airfoil}
\label{tab:sd7003clcd}
\begin{tabular}{lcccc}
\toprule
Author & Mean $C_l$ & Error Beck (\%) & Mean $C_d$ & Error Beck (\%) \\
\midrule
Garmann et al. ~\cite{Garmann_Visbal_2011}  & 0.969 & --                 & 0.039 & --              \\
Beck et al.    ~\cite{Beck_Bolemann_Flad_Frank_Gassner_Hindenlang_Munz_2014a}   & 0.932 & -- & 0.050 & -- \\
Explicit RK45 & 0.937 & 0.5 \% & 0.049  &  2 \%  \\
Half-Precision      & 0.938 & 0.6 \% & 0.049  &  2 \%   \\
K-Means Clustering     & 0.938   & 0.6 \%  & 0.049&   2 \% \\
\bottomrule
\end{tabular}
\end{table}

\subsection{NACA 0021 Airfoil in Deep Stall}
To rigorously evaluate the robust performance and stability limits of the proposed K-Means clustered block-Jacobi implicit framework, we consider the highly separated flow over a NACA 0021 airfoil operating in a deep stall regime. This configuration represents an exceptionally severe test case for scale-resolving simulations due to massive bluff-body type vortex shedding and highly unstable shear layers. The simulation is conducted at a chord-based Reynolds number of $Re = 270,000$, a free-stream Mach number of $M_\infty = 0.1$ at a fixed angle of attack of $\alpha = 60^\circ$. These flow conditions match extensive experimental benchmarks \cite{Swalwell2005} and previous high-fidelity numerical investigations \cite{Haase2009}, including the implicit large eddy simulation (ILES) of this configuration conducted by  \cite{Park_Witherden_Vincent_2017, Witherden_Jameson_2020} utilizing the PyFR solver.

\begin{figure*}
    \centering
    {\includegraphics[width=0.5\textwidth]{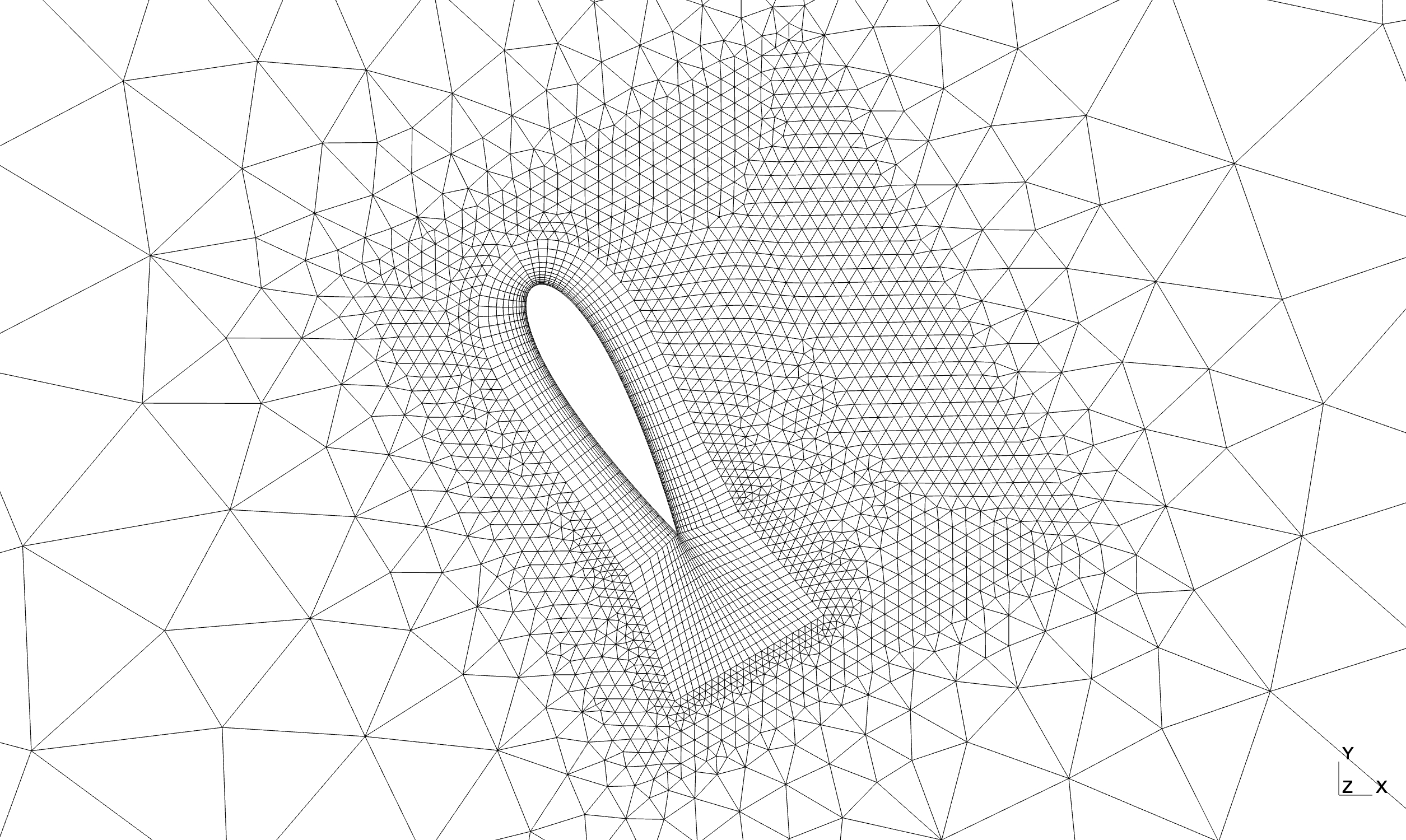}}%
    \caption{NACA0021 Unstructured Mesh}
    \label{fig:naca0021mesh}
\end{figure*}

The computational domain spans $30c$ in both the streamwise and crosswise directions relative to the nominal airfoil chord length $c$, with a spanwise extrusion width of $4c$. The boundary treatment enforces characteristic Riemann-invariant conditions at the far-field boundaries, an adiabatic no-slip condition along the solid airfoil surface and strict periodicity across the spanwise boundaries. The spatial domain is discretized using a mixed unstructured grid comprising a hexahedral boundary layer surrounded by a near-field region of mixed prismatic and tetrahedral elements. Pyramids are used for transitioning from the boundary--layer structured hexahedral mesh to the near--field tetrahedral mesh. The total number of degrees of freedom for the mesh is 28 million. To ensure geometric fidelity, quadratically curved elements are used. ~\Cref{fig:naca0021mesh} shows the mesh used for the simulation of NACA0021 airfoil. The test case is highly prone to aliasing-driven numerical instabilities~\cite{Park_Witherden_Vincent_2017} and capturing the characteristic low-frequencies require integrating the governing equations over a prolonged number of convective time scales. 

The spatial discretization is achieved via a high-order Flux Reconstruction scheme. The inviscid interface fluxes are computed using a Rusanov Riemann solver, while the viscous terms are handled via an LDG approach with an upwind parameter of $\beta = 1/2$ and a penalty parameter of $\tau = 1/10$. Solution and flux points within each hexahedral element are arranged via a tensor-product construction of Gauss--Legendre quadrature points. To mitigate under-resolved turbulent energy accumulation and stabilize the solution under severe separation, an approximate $L^2$ projection utilizing an $11^{th}$-order Gauss--Legendre quadrature rule is applied to anti-alias both the internal volume and interfacial boundary fluxes. The molecular fluid properties are defined by a Prandtl number of $Pr = 0.71$.

Temporally, the system is integrated using the matrix-free Jacobian-Free Newton-Krylov (JFNK) framework driven by the implicit second-order Trapezium Rule. The inner linear solver loop utilizes GMRES, which is preconditioned using a memory-bandwidth-optimized half-precision (FP16) block-Jacobi operator and the proposed K-Means clustered block-Jacobi strategy. With K-Means clustering, we use an average cluster size of 32 elements per cluster. This implicit framework is contrasted against the traditional explicit execution baseline governed by a low-storage RK45 scheme using a PI-type adaptive time-step controller with absolute and relative error tolerances set to $10^{-6}$.

\begin{figure}
    \centering
    {{\begin{tikzpicture}
\begin{axis}[
    grid=both,
    grid style={line width=.1pt, draw=gray!10},
    major grid style={line width=.2pt, draw=gray!30},
    yticklabel style={/pgf/number format/fixed, /pgf/number format/precision=4},
    scaled y ticks=false,
    xlabel={$x/C$},
    ylabel={$C_p$},
    legend cell align={left},
    legend style={font=\small, at={(axis cs:0.2, -1)},anchor=south west,draw=none}
]

\addplot[color=magenta, thick] 
    table[x=x, y=cptop, col sep=comma] {./data/naca0021_results/cpavg_rk45.csv};
\addlegendentry{Explicit RK45}

\addplot[color=magenta, thick, forget plot] 
    table[x=x, y=cpbot, col sep=comma] {./data/naca0021_results/cpavg_rk45.csv};



\addplot[color=black!60, thick] 
    table[x=x, y=cptop, col sep=comma] {./data/naca0021_results/cpavg_kmeans.csv};
\addlegendentry{KMeans clustering}

\addplot[color=black!60, thick, forget plot] 
    table[x=x, y=cpbot, col sep=comma] {./data/naca0021_results/cpavg_kmeans.csv};

\addplot[color=black!60, thick, dashed] 
    table[x=x, y=cptop, col sep=comma] {./data/naca0021_results/cpavg_half.csv};
\addlegendentry{Half precision}

\addplot[color=black!60, thick, dashed, forget plot] 
    table[x=x, y=cpbot, col sep=comma] {./data/naca0021_results/cpavg_half.csv};

\addplot[color=cyan, only marks, mark=o, thick] 
    table[x index=0, y index=1, col sep=comma] {./data/naca0021_results/exp.csv};
\addlegendentry{Swalwell ~\cite{Swalwell2005}}

\end{axis}
\end{tikzpicture}}}%
    \caption{Average Pressure Coefficient $C_p$ as a function of $x/C$ for Naca0021 airfoil}
    \label{fig:naca0021cp}
\end{figure}
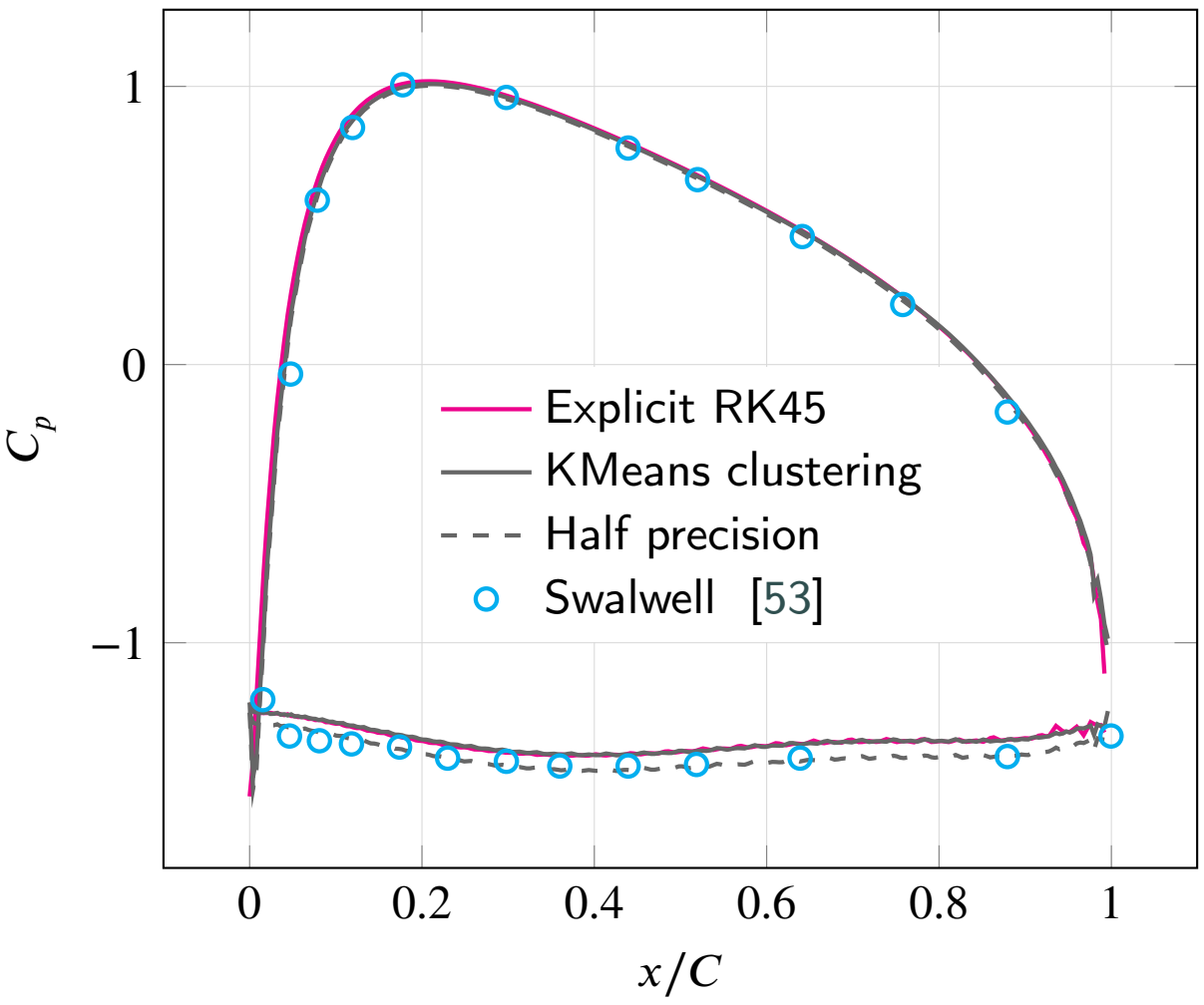

\begin{table}[htbp]
\centering
\caption{Solver convergence metrics, temporal step properties, and linear tolerances for the NACA 0021 airfoil}
\label{tab:naca0021wtime}
\begin{tabular}{lcccccc}
\toprule
Scheme & $\Delta t$ & Krylov Tol & Newton Tol. & Newton-GMRES/$\Delta t$ &  Wall-Time $5t_c$(s) & Speedup \\
\midrule
Explicit RK45 & 3e$-$5 & - & - & - & 10121 & 1.0$\times$ \\
\addlinespace
\\
Half-Precision &6e$-$4 & 5e$-$3 & 0.01 & 20 & 5100 & 2.0$\times$ \\
K-Means & 6e$-$4 & 5e$-$3 & 0.01 & 23 & 4050 & 2.5$\times$ \\
\bottomrule
\end{tabular}
\end{table}

\begin{figure*}
    \centering
    {\includegraphics[width=0.5\textwidth]{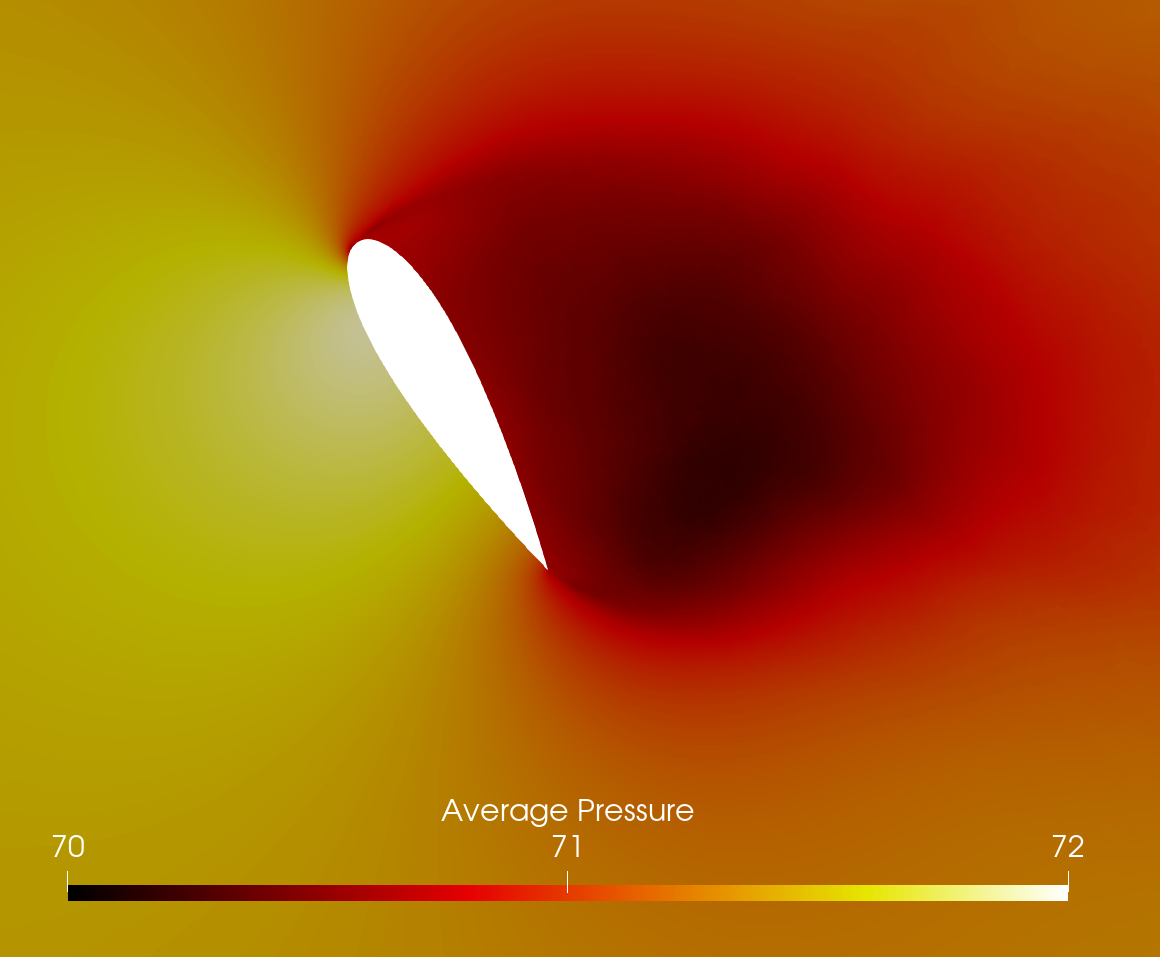}}%
    \caption{Time-averaged pressure over the Naca0021 at the mid-span plane obtained using implicit time stepping }
    \label{fig:naca0021pavg}
\end{figure*}

\begin{table}[htbp]
\centering
\caption{Comparison of time-averaged lift and drag coefficients for the NACA0021 airfoil in deepstall}
\label{tab:naca0021clcd}
\begin{tabular}{lcccc}
\toprule
Author & Mean $C_l$ & Error Swalwell (\%) & Mean $C_d$ & Error Swalwell (\%) \\
\midrule
Explicit RK45 & 0.927 & 0.5 \% & 1.528 &  1 \%  \\
Half-Precision      & 0.93 & 0.2\% & 1.54 &  0.3 \%   \\
K-Means Clustering     & 0.93   & 0.2 \%  & 1.54&   0.3 \% \\
Exp. Swalwell     ~\cite{Swalwell2005}   & 0.932 & -- & 1.545 & -- \\
PyFR    ~\cite{Park_Witherden_Vincent_2017}   & 0.953 & 2 \%  & 1.579 & 2 \%  \\
\bottomrule
\end{tabular}
\end{table}

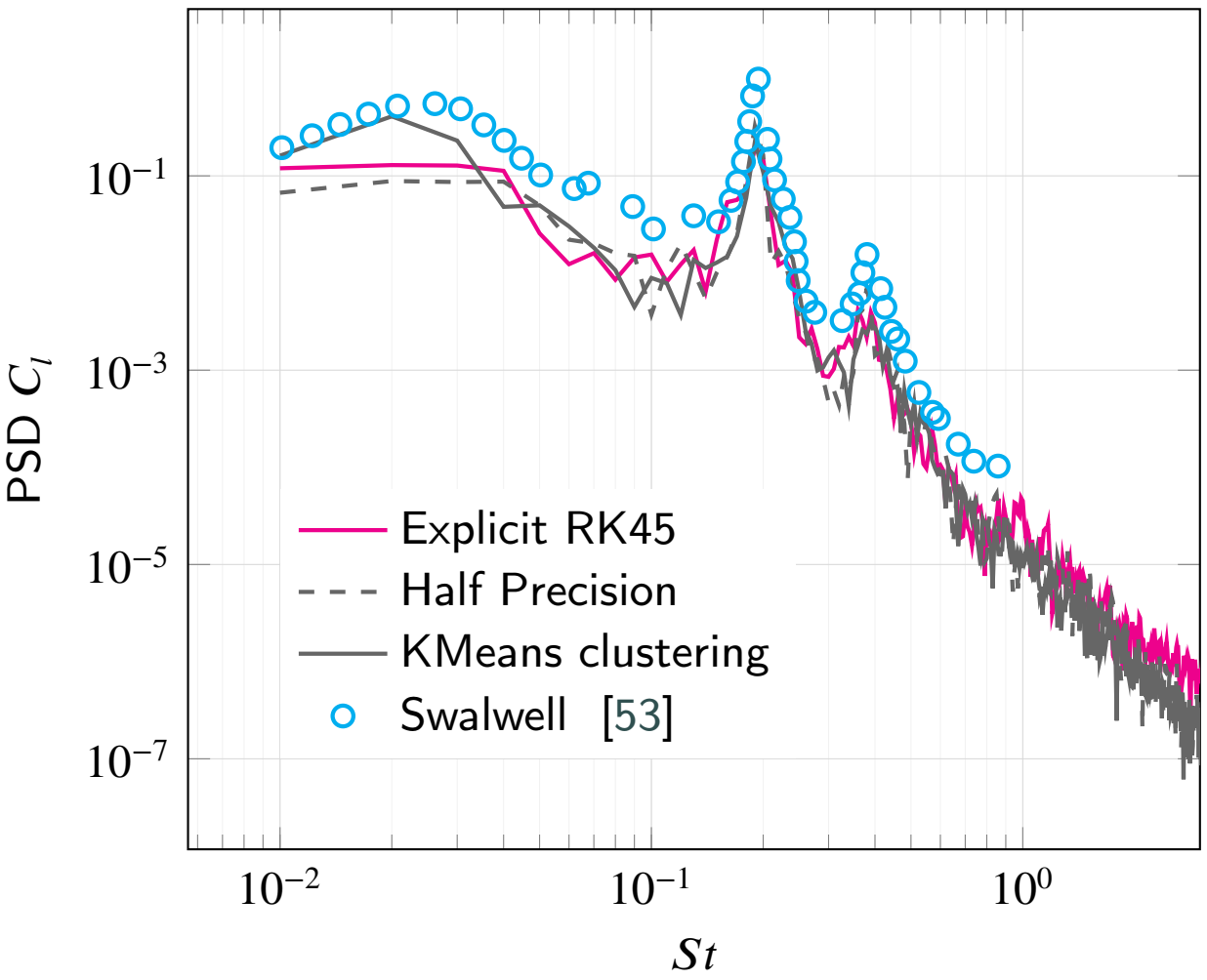
\begin{figure}
    \centering
    {{\begin{tikzpicture}
\begin{loglogaxis}[
    xmin=-0.006,
    xmax=3,
    grid=both,
    grid style={line width=.1pt, draw=gray!10},
    major grid style={line width=.2pt, draw=gray!30},
    yticklabel style={/pgf/number format/fixed, /pgf/number format/precision=4},
    scaled y ticks=false,
    xlabel={$St$},
    ylabel={PSD $C_l$},
    legend cell align={left},
    legend style={font=\small, at={(axis cs:0.01, 1e-7)},anchor=south west,draw=none}
]

\addplot[color=magenta, thick] 
    table[x=freq, y=psd, col sep=comma] {./data/naca0021_results/clfft_exp.csv};
\addlegendentry{Explicit RK45}

\addplot[color=black!60, thick, dashed] 
    table[x=freq, y=psd, col sep=comma] {./data/naca0021_results/clfft_half_v2.csv};
\addlegendentry{Half Precision}

\addplot[color=black!60, thick] 
    table[x=freq, y=psd, col sep=comma] {./data/naca0021_results/clfft_kms_v2.csv};
\addlegendentry{KMeans clustering}

\addplot[color=cyan, only marks, mark=o, thick] 
    table[x index=0, y index=1, col sep=comma] {./data/naca0021_results/clexp.csv};
\addlegendentry{Swalwell ~\cite{Swalwell2005}}

\end{loglogaxis}
\end{tikzpicture}}}%
    \caption{PSD of Lift Coefficient $C_l$ as a function of $x/C$ for NACA 0021 airfoil}
    \label{fig:naca0021cl}
\end{figure}

We compare the convergence statistics as well as the mean flow quantities of interest between the PyFR explicit and implicit time--stepping schemes. The simulations are run at $\wp = 1$ for $t_c = 100$ time units at a lower Reynolds number of 27000. After that, the simulation is run for another $t_c = 300$ units at $\wp = 4$. We compare both the half--precision and K-Means clustering preconditioning approaches used with Trapezium rule for implicit time--stepping.  \Cref{tab:naca0021wtime} shows the Krylov tolerances for the implicit time stepping framework as well as the wall-time
comparisons between the implicit and explicit schemes in PyFR. The implicit time–step is $20\times$ that of
the explicit scheme. The wall--time is representative of 5 flow--passes over the airfoil surface. For implicit time-stepping, we have an average of 1 Newton iteration per time–step and 20 Newton--GMRES iterations for half--precision while 23 iterations are done for K-Means clustered preconditioning approach. We obtain a speedup of $2.5\times$ with K-Means clustering compared to explicit RK45 scheme, while a speedup of $ 2\times$ is obtained with half--precision preconditioning. \Cref{tab:naca0021clcd} shows the aerodynamic coefficients for the implicit and explicit time-stepping schemes and a comparison is made with the experiment of Swalwell \cite{Swalwell2005}. Implicit time-stepping with both K-Means clustered Jacobians and half--precision preconditioning exhibits an error of negligible error in drag coefficient, while explicit time--stepping exhibits an error of $1\%$ in drag coefficient. The corresponding errors in lift coefficients are $0.3\%$ and $ 0.5\%$ respectively. \Cref{fig:naca0021cp} represents the average coefficient of pressure over the airfoil surface for explicit and implicit
time-stepping in PyFR. Results obtained with implicit time stepping match better with the experimental data of \cite{Swalwell2005} compared to the explicit RK45 scheme. \Cref{fig:naca0021pavg} shows the time-averaged pressure field over the NACA 0021 airfoil in deepstall. \Cref{fig:naca0021cl} shows the power-spectral density (PSD) of the lift coefficient plotted against the Strouhal number. To obtain the PSD, $C_l$ was sampled every $0.025$ $t_c$ units and the PSD was computed using Welch's method of periodograms \cite{WelchusefastFourier1967} with windows of length $4000 $ $t_c$ samples. We use a shift of $50 \%$ between consecutive windows. Both PyFR explicit and implicit schemes predict the same peak shedding frequency of 0.19 and a secondary peak at a Strouhal number of 0.38.

\section{Conclusion}
This work presents a GPU-efficient Flux Reconstruction (FR) framework using Jacobian-Free Newton--Krylov (JFNK) methods for implicit time integration, with a focus on reducing the computational cost of block Jacobi preconditioning. The central objective is to improve the efficiency of element-local preconditioner application, which represents a dominant cost in high-order implicit solvers at scale. The study demonstrates a K-means clustering strategy that groups element Jacobians and reuses representative block Jacobi preconditioners across similar elements. This approach maintains convergence behavior comparable to conventional element-wise preconditioning while significantly reducing preconditioner application costs. For three-dimensional compressible flow test cases, the proposed methodology achieves up to a $2.9\times$ reduction in total wall-clock time compared with conventional explicit time integration at equivalent resolution. These results highlight the potential of combining implicit time integration with accelerated preconditioning strategies to reduce the computational cost of implicit time stepping in high-order methods.

Several avenues remain for further improvement. Future work will investigate more advanced preconditioning strategies, such as ILU(0), which may improve convergence for strongly coupled or highly stiff systems. Alternative Krylov solvers, including TFQMR and BiCGSTAB, will also be explored for their potential performance benefits under different problem characteristics and memory constraints. Overall, this study demonstrates that Jacobian clustering provides a viable pathway toward scalable implicit high-order CFD solvers on modern GPU architectures, enabling substantial gains in computational efficiency while maintaining accuracy and robustness.
\section*{Acknowledgements}
\label{sec:ack}
This work was supported in part by the U.S. Air Force Office of Scientific Research via grant FA9550-21-1-0190 ("Enabling next-generation heterogeneous computing for massively parallel high-order compressible CFD") of the Defense University Research Instrumentation Program (DURIP) under the direction of Dr. Fariba Fahroo. Luigi Martinelli’s research was also supported by the NVIDIA Academic Grant Program through the provision of two RTX PRO 6000 Blackwell Max-Q Workstation Edition GPUs.

\bibliographystyle{unsrtnat}
\bibliography{reference}

\appendix
\appendix
\crefalias{section}{appendix}

\section{Llyod's Algorithm}\label{sec:algo}

\begin{algorithm}[]
\caption{Lloyd K-Means clustering algorithm}
\label{alg:kmeans_precond}
\begin{algorithmic}[1]
\REQUIRE Data set $\mathcal{D} = \{\mathbf{x}_1, \dots, \mathbf{x}_{n_{\text{eles}}}\}$, Number of clusters $K$, Convergence tolerance $\epsilon$, Maximum iterations $t_{\max}$.
\ENSURE Cluster assignments $\mathcal{C} = \{C_1, \dots, C_K\}$ and representative centroids $\mathcal{M} = \{\boldsymbol{\mu}_1, \dots, \boldsymbol{\mu}_K\}$.

\item[] \COMMENT{\textbf{Phase 1: Initialization}}
\STATE Initialize cluster centroids $\mathcal{M} = \{\boldsymbol{\mu}_1, \dots, \boldsymbol{\mu}_K\}$ using the $K$-means++ algorithm.

\item[]\COMMENT{\textbf{Phase 2: Lloyd's Iterative Optimization}}
\STATE Initialize iteration counter $t \leftarrow 0$.
\STATE Set initial centroid shift $\Delta \mu \leftarrow \infty$.

\WHILE{$\Delta \mu > \epsilon$ \AND $t < t_{\max}$}
    \STATE \COMMENT{\textit{1. Assignment Phase:}}
    \STATE Clear existing cluster assignments: $C_k^{(t)} \leftarrow \emptyset$ for $k = 1, \dots, K$.
    \FOR{each element $\mathbf{x}_e \in \mathcal{D}$}
        \STATE Determine closest representative centroid:
        \begin{equation*}
        k^* = \arg\min_{k \in \{1, \dots, K\}} \|\mathbf{x}_e - \boldsymbol{\mu}_k^{(t)}\|_2^2
        \end{equation*}
        \text{Assign element to cluster:} $C_{k^*}^{(t)} \leftarrow C_{k^*}^{(t)} \cup \{\mathbf{x}_e\}$.
    \ENDFOR
    
    \item[] \COMMENT{\textit{Update Phase:}}
    \STATE Store previous centroids: $\boldsymbol{\mu}_k^{\text{old}} \leftarrow \boldsymbol{\mu}_k^{(t)}$ for $k = 1, \dots, K$.
    \STATE Initialize tracking variables: $\Delta \mu \leftarrow 0$.
    \FOR{$k = 1$ \TO $K$}
        \IF{$|C_k^{(t)}| > 0$}
            \STATE Compute new mean centroid:
            \begin{equation*}
            \boldsymbol{\mu}_k^{(t+1)} = \frac{1}{|C_k^{(t)}|} \sum_{\mathbf{x}_e \in C_k^{(t)}} \mathbf{x}_e
            \end{equation*}
            \STATE Accumulate structural centroid shift:
            \begin{equation*}
            \Delta \mu \leftarrow \max\left(\Delta \mu, \|\boldsymbol{\mu}_k^{(t+1)} - \boldsymbol{\mu}_k^{\text{old}}\|_2\right)
            \end{equation*}
        \ENDIF
    \ENDFOR
    \STATE Increment iteration counter: $t \leftarrow t + 1$.
\ENDWHILE
\RETURN $\mathcal{C}, \mathcal{M}$
\end{algorithmic}
\end{algorithm}

\section{Time Spent in different GMRES Kernels}\label{sec:timegmres}
\pgfplotsset{compat=1.18}

\definecolor{rhscolor}{HTML}{56B4E9}
\definecolor{preccolor}{HTML}{E69F00}
\definecolor{redcolor}{HTML}{009E73}
\definecolor{axncolor}{HTML}{CC79A7}
\definecolor{dotcolor}{HTML}{0072B2}

\begin{tikzpicture}
\begin{axis}[
    xbar stacked,
    width=14cm, height=2.2cm,
    scale only axis,
    bar width=24pt,
    xmin=0, xmax=1,
    ymin=0.5, ymax=1.5,
    xtick={0,0.2,0.4,0.6,0.8,1},
    xticklabel={\pgfmathprintnumber{\tick}},
    ytick=\empty,
    axis x line*=bottom,
    axis y line=none,
    xlabel={Fraction of summed time},
    tick align=outside,
    tick label style={font=\small},
    label style={font=\small},
    xmajorgrids=true,
    grid style={gray!20},
    axis on top=false,
    enlarge y limits=false,
    nodes near coords={},
    legend style={
        at={(0.5,1.2)}, anchor=south,
        legend columns=5, draw=none,
        font=\small, /tikz/every even column/.append style={column sep=8pt}
    },
]
\addplot+[fill=rhscolor,draw=white,mark=none]
    coordinates {(0.36585365854,1)};
\addplot+[fill=preccolor,draw=white,mark=none]
    coordinates {(0.13008130081,1)};
\addplot+[fill=redcolor,draw=white,mark=none]
    coordinates {(0.02439024390,1)};
\addplot+[fill=axncolor,draw=white,mark=none]
    coordinates {(0.252032520325,1)};
\addplot+[fill=dotcolor,draw=white,mark=none]
    coordinates {(0.227642276425,1)};
\legend{RHS calls,Preconditioning,Reduction,\texttt{axnpby},\texttt{dot}}
\end{axis}
\end{tikzpicture}



\end{document}